\documentclass[aps, twocolumn, showpacs,superscriptaddress,nofootinbib,floatfix]{revtex4-2}
\usepackage{array}[=2016-10-06]

\usepackage[utf8]{inputenc}
\usepackage[T1]{fontenc}
\usepackage{amsmath}
\usepackage{amssymb}
\usepackage{amsthm}

\usepackage{booktabs}
\usepackage{physics}
\usepackage{titlesec}
\usepackage{hyperref}
\usepackage{stmaryrd}
\usepackage{graphicx} % Required for inserting images
\usepackage{tikz,lipsum,lmodern}
\usepackage[most]{tcolorbox}
\usetikzlibrary{trees}
\usepackage{bbm}
\usepackage{quantikz}
\usepackage{thmtools}
\usepackage{thm-restate}

\newcommand{\EE}{\mathbb{E}}
\newcommand{\PP}{\mathbb{P}}
\newcommand{\I}{\mathbbm{1}}

\newcommand{\RR}{\mathbb{R}}
\renewcommand{\Tr}{\text{Tr}}

\usepackage{xcolor}

\newcommand{\Prod}{\displaystyle\prod}

\newtheorem{theorem}{Theorem}
\newtheorem{lemma}{Lemma}

\newtheorem{proposition}{Proposition}

\makeatletter
\renewcommand\onecolumngrid{
  \do@columngrid{one}{\@ne}
  \def\set@footnotewidth{\onecolumngrid}
  \def\footnoterule{\kern-6pt\hrule width 1.5in\kern6pt}
}
\renewcommand\twocolumngrid{
  \def\footnoterule{
    \dimen@\skip\footins\divide\dimen@\thr@@
    \kern-\dimen@\hrule width.5in\kern\dimen@}
  \do@columngrid{mlt}{\tw@}
}
\makeatother

\begin{document}

\title{Brickwork circuits are approximate unitary 2-designs in logarithmic depth}
\author{Slimane Thabet}
\email{slimane.thabet@epfl.ch}
\affiliation{Institute of Physics, Ecole Polytechnique Fédérale de Lausanne (EPFL), Lausanne, Switzerland}
\affiliation{Centre for Quantum Science and Engineering, Ecole Polytechnique F\'{e}d\'{e}rale de Lausanne (EPFL),   Lausanne, Switzerland}
\author{Yanting Teng}
\affiliation{Institute of Physics, Ecole Polytechnique Fédérale de Lausanne (EPFL), Lausanne, Switzerland}
\affiliation{Centre for Quantum Science and Engineering, Ecole Polytechnique F\'{e}d\'{e}rale de Lausanne (EPFL),   Lausanne, Switzerland}
\author{Ricard Puig}
\affiliation{Institute of Physics, Ecole Polytechnique Fédérale de Lausanne (EPFL), Lausanne, Switzerland}
\affiliation{Centre for Quantum Science and Engineering, Ecole Polytechnique F\'{e}d\'{e}rale de Lausanne (EPFL),   Lausanne, Switzerland}
\author{Zoë Holmes}
\affiliation{Institute of Physics, Ecole Polytechnique Fédérale de Lausanne (EPFL), Lausanne, Switzerland}
\affiliation{Centre for Quantum Science and Engineering, Ecole Polytechnique F\'{e}d\'{e}rale de Lausanne (EPFL),   Lausanne, Switzerland}
\author{Armando Angrisani}
\affiliation{Department of Mathematical Sciences, University of Copenhagen, Copenhagen, Denmark}
\affiliation{Institute of Physics, Ecole Polytechnique Fédérale de Lausanne (EPFL), Lausanne, Switzerland}
\affiliation{Centre for Quantum Science and Engineering, Ecole Polytechnique F\'{e}d\'{e}rale de Lausanne (EPFL),   Lausanne, Switzerland}
\date{\today}
\begin{abstract}
    The convergence of random quantum circuits to the Haar measure has been studied extensively in quantum information theory. In particular, there has been growing interest in constructing approximate unitary $t$-designs in sublinear depth with relative error guarantees. For standard random circuit architectures such as brickwork circuits, it has remained open whether sublinear depth suffices. Bounds for weaker notions of design error, together with numerical evidence, have motivated the conjecture that brickwork circuits form approximate $t$-designs in logarithmic depth. We prove this conjecture for $t=2$, showing that brickwork circuits on $n$ qudits form approximate unitary $2$-designs with relative error $\varepsilon$ in depth $O(\log(n/\varepsilon))$, and we provide a Lean 4 formalization of the result using the \texttt{\textbf{lean-haar}} library. Our proof relies on representing the second-moment channel in the cumulative parities basis, which allows us to track the loss of input information layer by layer and bound the relative design error. We expect this approach to be of independent interest.
\end{abstract}

\maketitle

\section{Introduction}
Random quantum circuits are widely studied by the quantum information and quantum computing communities.
They constitute an indispensable primitive for several quantum computation procedures, including benchmarking quantum processors \cite{knill2008randomized, derbyshire2020randomized, heinrich2022randomized}, learning properties of quantum states \cite{huang2020predicting, elben2023randomized}, quantum cryptography \cite{molina2012optimal, ananth2024simultaneous, ambainis2009nonmalleable}, and quantum supremacy experiments \cite{arute2019quantum, bouland2019complexity, google2025observation}. They are also useful models for quantum many-body dynamics \cite{fisher2023random}, quantum chaos \cite{roberts2017chaos} and black-hole dynamics \cite{piroli2020random, hayden2007black}.

In the infinite-depth limit, random quantum circuits can converge to the Haar measure, the uniform probability distribution over unitary transformations \cite{mele2024introduction}. Many applications require only the first few moments of this distribution. Circuit ensembles reproducing these moments through order $t$ are called \emph{unitary $t$-designs}. Exact unitary $t$-designs are difficult to implement \cite{Nakata2021Exactdesigns}, motivating approximate designs.

The gold standard for quantifying this approximation is \emph{relative error}. An $\varepsilon$-approximate unitary $t$-design in this sense reproduces every ensemble-averaged outcome probability of an experiment applying the same sampled unitary at most $t$ times to within a multiplicative factor $1\pm\varepsilon$ of its Haar value \cite{schuster2025random}. Crucially, this guarantee allows sequential uses with arbitrary intermediate quantum operations, quantum memory, and measurement feedback. Relative error therefore certifies that a random circuit can replace a Haar-random operation within a larger quantum protocol.

\begin{figure}[h]
    \centering
    \includegraphics[width=0.95\linewidth]{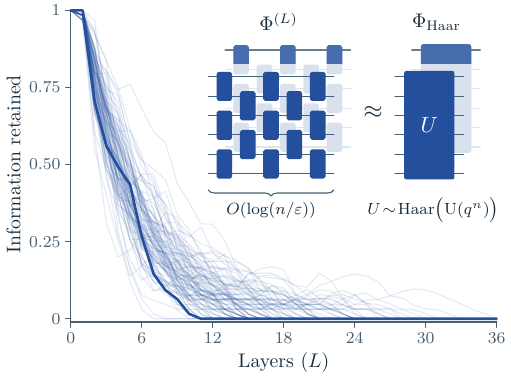}
    
\caption{The second moment channel of local brickwork circuits approximates the second moment Haar channel with logarithmic depth. Our proof maps the circuit second-moment dynamics to a Markov chain in the cumulative parities basis (Section~\ref{subsec:cumulative_parities}). The curves schematically illustrate how information about the initial configuration is lost over successive layers, for different realizations of this chain.}
    \label{fig:info_decay_schematic}
\end{figure}

A central question is how shallow, easily implemented circuits can achieve this guarantee. Early work established approximate unitary $2$-designs in linear depth \cite{harrow2009random}, and approximate unitary $t$-designs in $O(\operatorname{poly}(n,t))$ depth \cite{brandao2016local, harrow2023approximate}. This upper bound has been improved to $O(n\,t^{5+o(1)})$ \cite{haferkamp2022random}. Recent constructions achieve relative-error approximate unitary $t$-designs in logarithmic depth \cite{schuster2025random, laracuente2025approximate, du2026low}.
However, these latter guarantees rely on specially structured circuit constructions. Whether the same guarantees hold for standard local random dynamics has remained open, even for one-dimensional brickwork circuits, arguably one of the simplest families of local random circuits. These circuits consist of alternating layers of independent nearest-neighbor gates, making them both a simple architecture for quantum processors and a basic model of local quantum dynamics \cite{nahum2017quantum, turkeshi2025magic}. The block-brickwork construction of Ref.~\cite{schuster2025random} removes gates from a standard brickwork circuit. One might therefore expect that restoring these gates can only improve mixing. Yet inserting Haar-random gates can slow convergence \cite{belkin2025absencecensoringinequalitiesrandom}, so the logarithmic-depth guarantee for block circuits does not automatically extend to standard brickwork.

Several results establish weaker randomness guarantees for brickwork circuits. LaRacuente proved that they form additive-error approximate unitary $t$-designs at depth slightly larger than logarithmic \cite{laracuente2025quantum}. Heinrich et al.~\cite{heinrich2025anticoncentrationalmostneed} established logarithmic-depth convergence to approximate \emph{state $2$-designs}, deriving this result from anticoncentration \cite{dalzell2022random}. A state $t$-design is an ensemble of pure states whose first $t$ moments match those of Haar-random pure states. This controls random-state preparation, but does not establish the unitary-design property of the underlying circuits. Exact spectral gaps of the second moment channel have also been computed \cite{Deneris2025}, but they can only give a monomial design error bound. Numerical calculations of the relative unitary $2$-design error led the authors of Ref.~\cite{belkin2025apparentuniversalbehaviorsecond} to conjecture logarithmic-depth convergence for standard brickwork circuits.

In this work, we settle this open question for $t=2$ and prove the conjecture of Ref.~\cite{belkin2025apparentuniversalbehaviorsecond}. We show that standard one-dimensional brickwork circuits on $n$ qudits, composed of independent two-qudit Haar-random gates, form approximate unitary $2$-designs with relative error $\varepsilon$ in depth $O\!\left(\log(n/\varepsilon)\right)$.  
Thus, strong unitary randomness emerges at logarithmic depth from standard local random dynamics, without the additional structure of previous constructions.

We provide a formalization of our result in Lean 4, using the \texttt{\textbf{lean-haar}} library to formalize the action of Haar moment channels \cite{lee2026autoformalizationhaarmeasuretools}.

\section{Preliminaries}

\subsection{Moment channel and design error}

We consider a system of $n$ qudits of local dimension $q$. For a unitary ensemble $\mathcal{E}$, we define the $t$ moment channel as

\begin{equation}
    \Phi_{\mathcal{E}}^{(t)}(\cdot)=\EE_{U\sim \mathcal{E}}\left[U^{ \otimes t}\:(\cdot)\:U^{\dagger \otimes t}\right]
\end{equation}
and let $\Phi_{\text{Haar}}^{(t)}$ be the moment channel associated to the Haar measure. The Haar measure is the uniform measure over the set of unitaries of dimension $q^n$ and it is the unique measure left and right invariant by the action of any unitary \cite{mele2024introduction}. We also abbreviate as $\Phi_{\mathcal{E}}$ and $\Phi_{\text{Haar}}$ the second moment channels ($t=2$).

We say that $\mathcal{E}$ is an approximate 2-design with relative error $\varepsilon$ if

\begin{equation}
    (1-\varepsilon)\:\Phi_{\text{Haar}} \preceq \Phi_{\mathcal{E}} \preceq (1+\varepsilon)\:\Phi_{\text{Haar}}
\end{equation}
where $ \Phi \preceq \Psi$ if $\Psi - \Phi$ is completely positive \cite{harrow2023approximate, schuster2025random, du2026low}. It is one of the strongest measure of design error  and implies that \cite{heinrich2025anticoncentrationalmostneed} for all positive semi definite matrices $A, B$,

\begin{equation}
\label{eqn:design_error_operator}
\left|\frac{\Tr(A\:\Phi_{\mathcal{E}}(B))}{\Tr(A\:\Phi_{\text{Haar}}(B))}-1\right| \leq \varepsilon
\end{equation} 

Alternatively, we say that $\Phi_{\mathcal{E}}$ has an $\varepsilon$ \textit{state} 2-design error \cite{heinrich2025anticoncentrationalmostneed} when equation \ref{eqn:design_error_operator} is restricted to $B=(|0^n\rangle\langle 0^n|)^{\otimes 2}$.
We refer to \cite{harrow2023approximate} for a summary of other measures of design error and how they are linked together. In particular, $\mathcal{E}$ is an approximate $2$-design with \textit{additive} error $\varepsilon_{\mathrm{add}}$ if

\begin{align}
    ||\Phi_{\mathcal{E}} - \Phi_{\text{Haar}}||_{\diamond} \leq \varepsilon_{\mathrm{add}}
\end{align}

\subsection{Bounding the design error of brickwork circuits}

We consider 1D brickwork circuits on $n$ qudits, with $n$ even composed of an alternation of two layers
\begin{itemize}
    \item $U_{\text{odd}}$ composed of Haar random 2 qudits gates applied to sites $(i, \:i+1)$ with $i$ odd.
    \item $U_{\text{even}}$ composed of Haar random 2 qudits gates applied to sites $(i, \:i+1)$ with $i$ even. In an open chain, the last gate of this layer would be applied to $(n-2, n-1)$, and in a closed chain, it would be applied to $(n,\: 1)$.
\end{itemize}

We consider a circuit starting with an odd layer, followed by $L$ pairs of even and odd layers. We write the resulting unitary schematically as $U^{(L)} = (U_{\text{odd}}U_{\text{even}})^L\:U_{\text{odd}}$, where each layer in the expanded product is sampled independently. 
We also define the corresponding moment channels $\Phi_{\text{odd}}=\EE\left[U_{\text{odd}}^{\otimes 2}\:(\cdot)\:U_{\text{odd}}^{\dagger\:\otimes 2}\right]$, $\Phi_{\text{even}}=\EE\left[U_{\text{even}}^{\otimes 2}\:(\cdot)\:U_{\text{even}}^{\dagger\:\otimes 2}\right]$, and $\Phi^{(L)} = (\Phi_{\text{odd}} \circ \Phi_{\text{even}})^L\circ \Phi_{\text{odd}}$, and let $\Phi_{i, i+1}$ be the second moment channel of a local gate acting on sites $(i, i+1)$.\\

\begin{figure}
    \centering
    \includegraphics[width=0.95\linewidth]{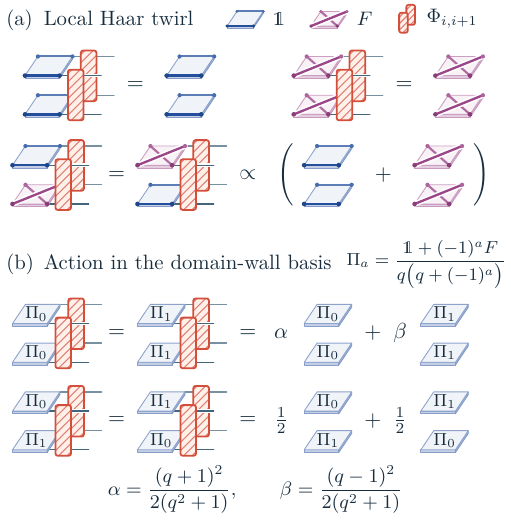}
    \caption{Illustration of the action of a local Haar twirl in the $\{\I, F\}$ basis and in the $\{\Pi_a\}$ basis.}
    \label{fig:pibasis}
\end{figure}

Previous works \cite{heinrich2025anticoncentrationalmostneed, belkin2025apparentuniversalbehaviorsecond} have established that the design error of brickwork circuits can be written as a maximization of Eq. \eqref{eqn:design_error_operator} over $A$ and $B$ among orthogonal basis elements of $\text{span}(\{\I, F\}^{\otimes n})$ where $\I$ and $F$ are respectively the identity and SWAP operator on two copies of one qudit.
More precisely, let the finite basis set of mutually orthogonal scaled projectors and their trace normalized counterparts

\begin{align}
    P_a &= \bigotimes_{i=1}^n (\mathbbm{1} + (-1)^{a_i}F)\\
    \Pi_a &= \frac{P_a}{\Tr(P_a)}
\end{align}
indexed by bitstrings $a \in \{0, 1\}^n$. We can express the design error as \cite{heinrich2025anticoncentrationalmostneed, belkin2025apparentuniversalbehaviorsecond}

\begin{equation}
\varepsilon = \max_{a,b} \frac{|\Tr(P_a(\Phi_{\mathcal{E}} - \Phi_{\text{Haar}})(P_b))|}{\Tr(P_a \Phi_{\text{Haar}}(P_b))}.
\end{equation}
Furthermore, the channel $\Phi_{\mathcal{E}} - \Phi_{\text{Haar}}$ is a positive semi definite superoperator for the brickwork circuit we consider, so this maximization can be further restricted by setting $a=b$. We will also work with normalized operators $\Pi_a$ so we will finally express the error as 
\begin{equation}
\label{eqn:design_error}
\varepsilon = \max_{a} \left|\frac{\Tr(\Pi_a\:\Phi_{\mathcal{E}}(\Pi_a))}{\Tr(\Pi_a \:\Phi_{\text{Haar}}(\Pi_a)) } - 1\right|.
\end{equation}
More details can be found in Appendix \ref{app:design_error}. Previous works \cite{heinrich2025anticoncentrationalmostneed, belkin2025apparentuniversalbehaviorsecond} have left the upper bounding of this expression as an open question.\\

\section{Main result}
We now state our main result, which shows that standard brickwork circuits form relative-error approximate unitary $2$-designs in logarithmic depth.
\begin{theorem}
\label{thm:main_result}
The relative $2$ design error of $\Phi^{(L)}$ on an open chain can be upper bounded by 
\begin{equation}
    \varepsilon_{\text{open}} \leq (1 + c\:r^L)^{n/2}-1
\end{equation}
with 
$r = \displaystyle\frac{2q}{q^2+1}, \quad c=\displaystyle\frac{(q+1)^2}{(q-1)^2}
$. 
In order to achieve an approximate 2-design with relative  error $\varepsilon\leq 1$, it is sufficient to choose $L$ such that
\begin{equation}
    L \geq \frac{\ln(n/\varepsilon)}{\ln(1/r)} + \frac{\ln(c/(2\ln(2)))}{\ln(1/r)} = O(\log(n/\varepsilon))
\end{equation}
\end{theorem}

Theorem~\ref{thm:main_result} establishes that using standard brickwork circuits on $n$ qubits, a depth of $27\cdot \ln(n/\varepsilon)+54$ would be sufficient to have an $\varepsilon$-approximate $2$ design. This is an improvement over the construction of \cite{schuster2025random} with the exact 2-designs of \cite{maslov2023cnot}, that would need a depth of $40\cdot \ln(n/\varepsilon)+48$. More details can be found in Appendix \ref{app:applications}. We only compared architectures with nearest neighbors connectivity and we used the optimal construction of \cite{bravyi20226} for exact 2-designs on 2 qubits.

Beyond the depth improvement, the relative-error guarantee extends the applicability of our result compared with earlier bounds for weaker notions of design error in standard brickwork circuits~\cite{laracuente2025quantum}. Consider any experiment that uses the same sampled unitary at most twice, with both applications in the forward direction. Replacing a Haar-random unitary by a sample from a relative-error $\varepsilon$-approximate $2$-design changes the ensemble-averaged probability of every event by at most a multiplicative factor $1\pm\varepsilon$. This operational interpretation is stated in Lemma~\ref{lem:relative-two-uses} in Appendix~\ref{sec:need-relative-error}. Choosing $\varepsilon=n^{-a}$ for any fixed $a>0$, our theorem therefore allows the Haar-random unitary in such experiments to be replaced by a logarithmic-depth brickwork circuit with inverse-polynomial error.

An additive-error guarantee alone does not provide the same conclusion. In Appendix~\ref{sec:need-relative-error}, we describe an ensemble that is an approximate unitary $2$-design with exponentially small additive error, yet every sampled unitary satisfies
\begin{equation}
    U^2=I.
\end{equation}
Applying the same sampled unitary twice therefore gives a deterministic return to the initial state. For a Haar-random unitary, the corresponding return probability is exponentially small. Thus, even exponentially small additive design error can coexist with a constant discrepancy in a two-use experiment.

\section{Sketch of proof}

Our proof starts by mapping the action of the second moment channel to a Markov chain. We would then like to understand how quickly the chain forgets its initial configuration within each parity sector, but this is easier said than done. The key step is a change of variables that allows us to see how information is lost layer by layer, as illustrated in Fig.~\ref{fig:info_decay_schematic}. The broad steps of the proof are as follows.

In Section~\ref{subsec:elementary_markov_chain}, we express the action of each local second moment channel in the domain-wall basis, as shown in Fig.~\ref{fig:pibasis}. This gives us a Markov chain on bit-strings. We first express the relative design error in terms of the return probabilities of this chain (Lemma~\ref{lemma:invariant_distribution}). Lemma~\ref{lemma:design_error_chi_square} then expresses the error as the maximum over bitstrings of the $\chi^2$ divergence between the distribution after the first $L+1$ layers and the one corresponding to the Haar random.

In Section~\ref{subsec:cumulative_parities}, we map each domain wall bitstring $a$ to its cumulative parities denoted by $y$ and we express the Markov chain in this new basis. 
In this basis, each local update acts on a single bit $y_i$. With probability $r$, the bit copies a uniformly chosen neighbor. With probability $1-r$, it is replaced by a fresh, unbiased bit. We represent these choices by a random graph, as illustrated in Fig.~\ref{fig:pi_to_y}. 

In Section~\ref{subsec:convergence}, we combine three short lemmas to obtain the desired bound. For a fixed graph, the output depends on the input only through the paths that have no loss of information. We call these inputs the \emph{ancestors}. We can use this to reduce the problem to analyzing the marginal of the stationary distribution on the ancestors (Lemma~\ref{lemma:chi_square_bound_ancestors}). We then bound the divergence for each graph by a quantity that depends only on the number of ancestors (Lemma~\ref{lemma:bound_marginal_ancestors}). Finally, we bound the probability that information from a given set of initial sites propagates all the way to the output. By counting all possible choices of these sites and averaging over the random graphs, we obtain the desired upper bound on the design error (Lemma~\ref{lemma:bound_ancestors_count}).

A list of the main notations is available in table \ref{tab:notation} of Appendix \ref{app:notations}.

\subsection{Mapping the design error to a Markov chain}
\label{subsec:elementary_markov_chain}

We will start by detailing the action of the moment channels in the $\{\Pi_a\}$ basis, and write it as a Markov chain in the space of bitstrings $a \in \{0, 1\}^n$. It is similar to previous works (see \cite{Deneris2025}, \cite{google2025observation} Appendix IV.A.1, or \cite{dalzell2024random} Appendix A.1). The global Haar moment channel will be described as the stationary distribution of this Markov chain, and the design error will be a divergence between the output distribution and the stationary distribution.

The action of  $\Phi_{i, i+1}$ in the $\{\I, F\}^{\otimes 2}$ basis can be written as \cite{Deneris2025, mele2024introduction} $\Phi(\I\I) = \I\I, \:\: \Phi(FF) = FF$ and $\Phi(\I F) = \Phi(F\I) = \gamma (\I\I + FF)$ with $\gamma = q/(q^2+1)$. We can therefore express $\Phi$ in the $\{\Pi_{00}, \:\Pi_{01},\: \Pi_{10}, \:\Pi_{11}\}$ basis as a Markov process with a column stochastic transition matrix

\begin{align}
\label{eqn:elementary_markov_matrix}
    &\Gamma = \begin{pmatrix}
    \alpha & 0 & 0 & \alpha \\
    0 & 1/2 & 1/2 & 0 \\
    0 & 1/2 & 1/2 & 0 \\
    \beta & 0 & 0 & \beta
    \end{pmatrix},
\end{align}
with $\alpha = \displaystyle\frac{(q+1)^2}{2(q^2+1)} \text{ and }\beta = \displaystyle\frac{(q-1)^2}{2(q^2+1)}$. This action is illustrated in Fig. \ref{fig:pibasis}. The full derivation is detailed in Appendix \ref{app:elementary_markov_process}. 
We can see that there are two preserved parity sectors $\{\Pi_{00}, \Pi_{11}\}$ and $\{\Pi_{01}, \Pi_{10}\}$. 

Each elementary moment channel can be represented as a Markov process, therefore the full channel can also be represented as a Markov process. Let $\Lambda_{\text{odd}}$, $\Lambda_{\text{even}}$ be the transition matrices corresponding to $\Phi_{\text{odd}}$ and $\Phi_{\text{even}}$, respectively, and $\Lambda^{(L)}$ the transition matrix associated to $\Phi^{(L)}$. Since each elementary moment channel preserves the parity of the two sites it is applied to, an important feature of the global channel is that it will  also preserve the global parity.

We will now relate the design error (Eq. \eqref{eqn:design_error}) to the transition probabilities of this Markov chain and its stationary distribution. The expression is formalized in Lemma \ref{lemma:invariant_distribution}.

\begin{restatable}[]{lemma}{invariantDistribution}
\label{lemma:invariant_distribution}

The design error can be expressed as
\begin{equation}
\label{eqn:design_error_markov}
\varepsilon = \max_{a} \left|\frac{\Lambda^{(L)}_{aa}}{\pi(a)} - 1\right|.
\end{equation} with 

\begin{align}
    \pi(a) &:= \frac{\Tr(P_a)}{\sum_{b,\: (-1)^{|b|} = (-1)^{|a|}}\Tr(P_b)}
\end{align}

where $\pi$ is the invariant probability distribution of the Markov process, associated to the parity sector of $a$.

\end{restatable}

We give a full proof of this lemma in Appendix \ref{app:proof_invariant_distribution}, and we give below the intuition behind it. The high level idea is that $\Tr(\Pi_a \:\Phi^{(L)}(\Pi_a))$ can be expressed with the transition probability $\Lambda_{aa}^{(L)}$ and $\Tr(\Pi_a \:\Phi_{\text{Haar}}(\Pi_a))$ can be expressed with the invariant probability distribution. It is intuitive from the fact that the Haar measure is left and right invariant.

We can write $\Phi^{(L)}(\Pi_a)$ in the $\{\Pi_a\}$ basis as a function of $\Lambda^{(L)}$ and we can project it on $\Pi_a$ using the fact that the $\Pi_a$s form an orthogonal basis.
\begin{align}
    \Phi^{(L)}(\Pi_a) &= \sum_x \Lambda_{xa}^{(L)}\Pi_x\\
    \Tr(\Pi_a \:\Phi^{(L)}(\Pi_a)) &= \Lambda^{(L)}_{aa} \: \Tr(\Pi_a^2)
\end{align}
Similarly, we can relate $\Phi_{\text{Haar}}(\Pi_a)$ to the stationary distribution of this Markov chain. It is a projection on the subspace spanned by $\{\I,\: F\}^{\otimes n}$ therefore it can be decomposed as
\begin{equation}
    \Phi_{\text{Haar}}(\Pi_a) = \sum_x \pi(x) \: \Pi_x
\end{equation}
where for all $x$, $\pi(x)$ is a coefficient (we don't assume anything more about it at the moment) and $\pi$ is the vector with $\pi(x)$ as entries.  $\Phi^{(L)}\circ\Phi_{\text{Haar}} = \Phi_{\text{Haar}}$ because the Haar measure is left invariant so we have that

\begin{equation}
    \Phi^{(L)}\circ\Phi_{\text{Haar}}(\Pi_a) = \sum_x (\Lambda\pi)(x) \: \Pi_x = \sum_x \pi(x)\: \Pi_x
\end{equation}
Therefore $\Lambda \pi = \pi$ and $\pi$ is an eigenvector of $\Lambda$ with eigenvalue 1. We will now show that $\pi$ is the unique invariant distribution of the Markov chain associated to the parity sector of $a$.

Let us first show that there exists a unique invariant distribution within each parity sector. All bitstrings are attainable from $\Pi_a$ within the parity sector of $a$ if $L$ is large enough. Therefore, there exists $L$ large enough such that $\Lambda^{(L)}$ has only positive coefficients in each parity sector blocks. By the Perron-Frobenius theorem \cite{maccluer2000many}, there exist two eigenvectors of $\Lambda^{(L)}$ with eigenvalue 1, each one with positive coefficients on a given parity sector, and zero elsewhere. 
In the Appendix \ref{app:proof_invariant_distribution}, we show that $\pi(x)= 0$ if $x$ lies outside the parity sector of $a$.

$\pi$ is therefore proportional to the invariant probability distribution associated to the parity sector of $a$.
We finally show that $\pi$ is normalized, by exploiting the fact that the Haar moment channel is trace preserving.

\begin{align}
    \Tr(\Phi_{\text{Haar}}(\Pi_a)) &=\Tr(\Pi_a) \\
   \sum_x \pi(x)\:\Tr(\Pi_x) &= 1\\
   \sum_x \pi(x) &= 1
\end{align}

Substituting this into Eq. \eqref{eqn:design_error} gives the first part of lemma \ref{lemma:invariant_distribution}.

\begin{align}
    \frac{\Tr(\Pi_a\:\Phi_{\mathcal{E}}(\Pi_a))}{\Tr(\Pi_a \:\Phi_{\text{Haar}}(\Pi_a)) } = \frac{\Lambda^{(L)}_{aa} \: \Tr(\Pi_a^2)}{\pi(a) \: \Tr(\Pi_a^2)} = \frac{\Lambda^{(L)}_{aa}}{\pi(a)}
\end{align}

We can now wonder what would be the expression of $\pi$. If we look at the expression of $\Phi_{i, i+1}$ in Eq. \eqref{eqn:elementary_markov_matrix}, we can remark as $\alpha = \displaystyle\frac{\Tr(P_{00})}{\Tr(P_{11}) + \Tr(P_{00})}$ and $ \displaystyle\beta = \frac{\Tr(P_{11})}{\Tr(P_{11}) + \Tr(P_{00})}$, a distribution proportional to $\left[\Tr(P_{00}), \:\Tr(P_{11})\right]^\top$ in the even parity sector would be invariant under the action of $\Gamma$. It feels then natural to choose the distribution proportional to $\Tr(P_a)$ as a candidate for the global stationary distribution, which gives the second part of lemma \ref{lemma:invariant_distribution}.
\\

It would be natural to study the spectral gap of this Markov chain to quantify the convergence towards the stationary distribution. Unfortunately, such a bound would give a monomial design error \cite{harrow2023approximate} which is weaker than the relative error bound that we are interested in. It has been fully derived in \cite{Deneris2025}. Translating a spectral gap bound to a relative error bound would introduce a dimensional prefactor growing exponentially in $n$ and thus failing to achieve a sublinear depth \cite{brandao2016local, allen2024conditional}.\\

Before moving on to the next main idea of the proof, it will be convenient to rewrite the design error in Eq. \eqref{eqn:design_error_markov} as a chi-square divergence between the output probability distribution starting from $a$ and the stationary distribution. For two probability distributions $\mu$ and $\nu$ with the support of $\mu$ included in the one of $\nu$, the chi square divergence is defined as (\cite{polyanskiy2025information} chapter 7)
\begin{equation}
    \chi^2(\mu\:||\:\nu) := \sum_x \frac{(\mu(x) - \nu(x))^2}{\nu(x)} = \sum_x \frac{\mu(x)^2}{\nu(x)} - 1
\end{equation}
This divergence satisfies a data processing inequality, which will be useful in the next step. The formal statement expressing the design error as a chi square divergence is detailed in lemma \ref{lemma:design_error_chi_square}.

\begin{restatable}[]{lemma}{errorChiSquare}
\label{lemma:design_error_chi_square}
     Let $\Lambda^{(L)} = (\Lambda_{\text{odd}}\Lambda_{\text{even}})^{L}\Lambda_{\text{odd}}$
    
    Then we have for all $a$,
    \begin{align}
    \frac{\Lambda^{(L)}_{a, a}}{\pi(a)}-1 = \chi^2\left(\tilde\Lambda\; e_a\big|\big| \pi\right)
    \end{align}
with $\tilde \Lambda = \Lambda^{(L/2)}$ if $L$ is even, and $\tilde \Lambda = \Lambda_{\text{even}}\Lambda^{((L-1)/2)}$ if $L$ is odd, and
   where $e_a$ is the standard basis vector of $\RR^{2^n}$ indexed by $a$. The design error is therefore
    \begin{equation}
    \label{eqn:design_error_chi_square}
        \varepsilon = \max_a\: \chi^2\left(\tilde\Lambda\; e_a\big|\big| \pi\right)
    \end{equation}
\end{restatable}

We will give a full proof in Appendix \ref{app:proof_design_error_chi_square} and develop the intuitions here, and we will assume $L$ even for simplicity. We can show that $\Lambda^{(L/2)}$ satisfies a detailed balance relationship, i.e. for all $u, v$
\begin{equation}
    \pi(v) \: \Lambda_{uv}^{(L/2)} = \pi(u) \: \Lambda_{vu}^{(L/2)}
\end{equation}

Because the channel $\Phi_{\text{odd}}$ is a projector, we have that $\Lambda_{\text{odd}}^2 = \Lambda_{\text{odd}}$ which implies $\Lambda^{(L)} = (\Lambda^{(L/2)})^2$. 
We can decompose a trajectory from $a$ to $a$ after $L$ steps as a trajectory from $a$ to an intermediate step $x$ after $L/2$ steps and then from $x$ to $a$ in the remaining $L/2$ steps. The transition probability from $a$ to $a$ is therefore the sum over all the intermediate steps of the probabilities corresponding to each trajectory. We can then write
\begin{align}
    \frac{\Lambda^{(L)}_{aa}}{\pi(a)} &= \frac{1}{\pi(a)}\sum_x \Lambda^{(L/2)}_{ax}\Lambda^{(L/2)}_{xa} = \sum_x \frac{\left(\Lambda^{(L/2)}_{xa}\right)^2}{\pi(x)}\\
\end{align}

We then have
\begin{align}
    \frac{\Lambda^{(L)}_{aa}}{\pi(a)}-1 &=\chi^2\left(\Lambda^{(L/2)}e_a\:||\: \pi\right)
\end{align}

\subsection{Change of variables to the cumulative parities}
\label{subsec:cumulative_parities}

In this subsection we will explain the key technical step of the proof: the change of variables from the bitstring $a$ to its cumulative parities. We will express the Markov chain in this new space, and show that it follows the same spin dynamics as the one described by Glauber \cite{glauber1963time}. It offers suitable properties to be more easily exploited. 

Let us first explain why we would make such a change of variables. The expression of the design error of Eq. \eqref{eqn:design_error_chi_square} requires to perform a maximization over an exponentially large set of elements, so we wish to group together elements that will generate the same output distribution. In particular, one can easily observe that after the action of an elementary moment channel $\Phi_{i, i+1}$, the elements $(a_i, a_{i+1})$ with the same parity will generate the same output distribution. That is why we would look for a variable that keeps track of those conserved quantities.

\begin{figure*}
    \centering
    \includegraphics[width=0.98\linewidth]{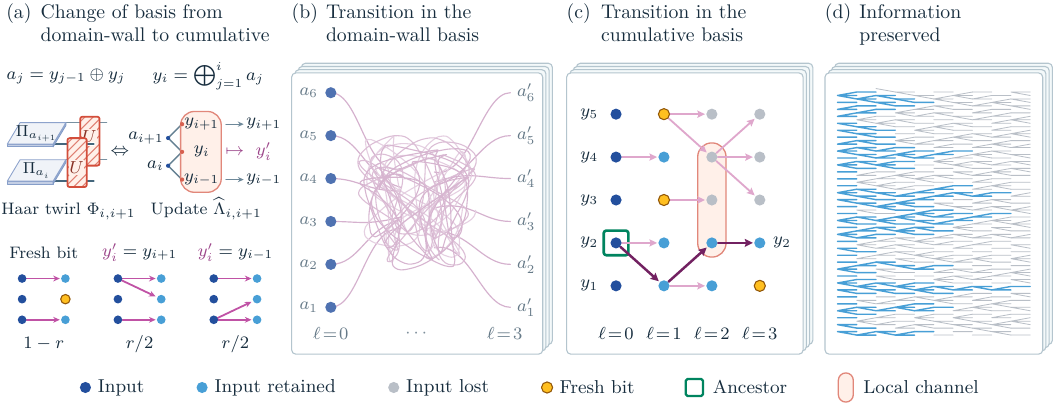}
    \caption{Illustration of the action of moment channels in the cumulative parities basis. (a): action of a local moment channel in the cumulative parities basis, with different update rules. (b): The dynamics in the domain wall basis is difficult to exploit for our purpose. (c): The dynamics in the cumulative parities basis can be decomposed as a graph denoting all the copying actions, and all generated fresh bits. The output distribution depends only on the input through the ancestor sites, the ones that will be copied from the beginning to the end. (d): Snapshot of one simulated graph on 50 sites and 10 layers, $y_0$ and $y_n$ are omitted because they stay invariant. Very few ancestor paths survive from the beginning to the end, illustrating the exponential convergence to the stationary distribution. }
    \label{fig:pi_to_y}
\end{figure*}

We map a bitstring $a$ to a bitstring $y$ representing its cumulative parities defined by

\begin{align}
    y_0 &= 0\\
    y_i &= \sum_{j=1}^i a_j \quad \text{mod } 2
\end{align}

There is a bijection between $a$ and $y$, let $y^{(a)}$ be the bitstring $y$ associated to $a$, and without any specification, the notation will be abbreviated to $y = y^{(a)}$. Let $\hat \Lambda$ be the probability transition matrix in the $y$ space, and $\hat \pi$ the distribution associated to $\pi$, such that $
    \hat\Lambda_{y^{(a)}, y^{(b)}} = \Lambda_{ab}$ and $
    \hat \pi (y^{(a)}) = \pi(a)$.

We can express $a$ as a function of $y$ by the formula 
\begin{align}
    a_i = y_{i-1}\oplus y_i
\end{align}
where $\oplus$ denotes the boolean addition. If we see $y$ as a spin chain, we can interpret $a$ as the \textit{domain walls} of this chain. The analogy with domain walls has already been used by \cite{Deneris2025} to compute the spectral gap of the moment channel. We will see however that the dynamics of the process in the cumulative parities basis has more interesting properties.

The design error can then be written as 

\begin{align}
    \varepsilon &= \max_a \:\chi^2\left(\Lambda^{(L/2)}e_a\:||\: \pi\right) =\max_a \chi^2\left(\hat\Lambda^{(L/2)}e_{y^{(a)}}\:||\: \hat\pi\right)
\end{align}

We will now look at how an elementary moment channel $\Phi_{i, i+1}$ will act in the $y$ space, after we know its action on $(a_i, a_{i+1})$. First, we notice that only $y_i$ will get modified. Indeed, for $j<i$, $y_j$ does not contain $a_i$ or $a_{i+1}$ so it stays intact. Furthermore, for $j \geq i+1$, $y_{j} = y_{i-1}\oplus a_i\oplus a_{i+1}\oplus ...$ where $\oplus$ is the boolean addition. $a_i\oplus a_{i+1}$ is the parity of the pair $(a_i, a_{i+1})$, the operation is parity conserving so it stays invariant. We conclude that only $y_i$ will get affected. We can write the action of $\Phi_{i, i+1}$ in the $y$ basis depending on the values of $[y_{i-1}, y_i, y_{i+1}]$. We need the value of $y_{i-1}$ because the values of $y_i$ and $y_{i+1}$ are not enough to determine the pair $(a_i, a_{i+1})$. It is therefore an $8\times 8$ matrix in the basis elements $\{[000], \: [010], \:[001], \:[011],\:[100], \: [110], \:[101], \:[111]\}$ corresponding to the possible values of $[y_{i-1}, y_i, y_{i+1}]$. This matrix is given by

\begin{align}
\widehat{\Lambda}_{i,i+1}
=
\begin{pmatrix}
\alpha & \alpha & 0 & 0 & 0 & 0 & 0 & 0\\
\beta & \beta & 0 & 0 & 0 & 0 & 0 & 0\\[3pt]
0 & 0 & 1/2 & 1/2 & 0 & 0 & 0 & 0\\
0 & 0 & 1/2 & 1/2 & 0 & 0 & 0 & 0\\[3pt]
0 & 0 & 0 & 0 & 1/2 & 1/2 & 0 & 0\\
0 & 0 & 0 & 0 & 1/2 & 1/2 & 0 & 0\\[3pt]
0 & 0 & 0 & 0 & 0 & 0 & \beta & \beta\\
0 & 0 & 0 & 0 & 0 & 0 & \alpha & \alpha
\end{pmatrix}.
\end{align}
It is a block diagonal matrix with blocks of size $2$, because only $y_i$ gets modified.\\
 
 At first sight, it does not seem that we gained much by this new change of basis, but we can show that we can extract from $\widehat{\Lambda}_{i,i+1}$ a matrix corresponding to a maximum mixing of the bit $y_i$. We define $r:=\alpha - \beta$ which gives us $\beta = (1-r)/2$,  
   we can extract from $\widehat{\Lambda}_{i,i+1}$ the matrix
  \begin{align}
  (1-r)\begin{pmatrix}
       J & 0 & 0 & 0\\
      0 &  J & 0 & 0\\
      0 & 0 &  J & 0\\
      0 & 0 & 0 &  J\\
  \end{pmatrix}
  \end{align}
  where $J=\displaystyle\frac{1}{2}\begin{pmatrix}1&1\\1&1\end{pmatrix}$ represents a maximal mixing of $y_i$. We can write $\widehat{\Lambda}_{i,i+1}$ as a mixture of 3 matrices
  \begin{align}
      \widehat{\Lambda}_{i,i+1} = (1-r)\hat\Lambda^{\text{random}} + \frac{r}{2}\hat\Lambda^+ + \frac{r}{2}\hat\Lambda^-
  \end{align}
  Their expressions are fully available in Eq. (\ref{eqn:lambda_mixture}) in Appendix \ref{app:decomposition_lambda}.

 Each of these matrices is column stochastic and can be identified as a Markov process.
 We can then decompose $\Phi_{i, i+1}$ into a mixture of three stochastic maps 
\begin{align}
        \Phi_{i, i+1} = (1-r)\:\Phi^{\text{random}} + \frac{r}{2}\:\Phi^+ +\frac{r}{2}\:\Phi^-
    \end{align}
 We dropped the dependence on $i$ of $\Phi^{\text{random}}, \: \Phi^+, \:\Phi^-$ for better clarity. The action of these three stochastic maps can be written as
\begin{align}
        &\Phi^{\text{random}}\big([y_{i-1},\: y_i,\: y_{i+1}]\big) \\&= \frac{1}{2}[y_{i-1},\: 0,\: y_{i+1}]+\frac{1}{2}[y_{i-1},\: 1,\: y_{i+1}]\\
        &\Phi^{-}\big([y_{i-1},\: y_i,\: y_{i+1}]\big) =[y_{i-1},\: y_{i-1},\: y_{i+1}]\\
        &\Phi^{+}\big([y_{i-1},\: y_i,\: y_{i+1}]\big) =[y_{i-1},\: y_{i+1},\: y_{i+1}]
\end{align}
$\Phi^{\text{random}}$ is the map that will output a uniform mixture of $y_i=0$ and $y_i=1$ for all values of $y_{i-1}$ and $y_{i+1}$. $\Phi^+$ is the map that will copy the value of $y_{i+1}$ into $y_i$ and $\Phi^-$ is the map that will copy the value of $y_{i-1}$ into $y_i$. The mapping from $a$ to $y$ and the action of $\Phi_{i, i+1}$ in the $y$ basis are illustrated in Fig. \ref{fig:pi_to_y} (panel (a)).

We remark that a closely related dynamics arise in the noisy voter model, where each bit copies another bit or is replaced by a fresh random bit~\cite{cox2016cutoff}.

Our change of variables provides a natural connection to statistical physics. Introducing the spin variables $\sigma \in \{-1,1\}^n$, defined by $\sigma_i = (-1)^{y_i}$, we find that the spins evolve according to the widely studied Glauber dynamics \cite{glauber1963time}. We give more details in Appendix \ref{app:decomposition_lambda}. Previous work has used tools from statistical physics to study random quantum circuits \cite{hunter2019unitary}. We leave for future work the question of how established results on Glauber dynamics can be applied to the study of unitary designs.

The output distribution after the action of $\Phi^{\text{random}}$ is independent of the value of $y_i$, we can say that it erases some of the information contained in $y$. Therefore, the dependence on $a$ of the output distribution $\hat\Lambda^{(L/2)}e_{y^{(a)}}$ will only be preserved through the channels $\Phi^{-}$ and $\Phi^{+}$. We can already guess that the information will be erased at an exponential rate and this mechanism will lead to a convergence to the global Haar moment in a logarithmic number of steps. In the next subsection, we will see how to formalize this fact and prove the convergence of the Markov chain in the $y$ basis.

In the previous section, we made a change of variable from a bitstring $a$ to its cumulative parities. We have detailed how to express the Markov chain in this new variable, and we will now prove the convergence of this Markov chain to the stationary distribution at an exponential rate.\\

For the next steps, it will be useful to switch to a graphical representation of the action of $\Phi^{(L)}$ on the variables $y$.
We can express the output probability of the channel $\Phi_{i, i+1}$ acting on $[y_{i-1},\: y_i,\:
y_{i+1}]$ by the probability distribution of a stochastic process. This process assigns a new value $y_i'$ to $y_i$ with the following rule

    \begin{equation}
    y_i'=\begin{cases}
        \xi \text{ with probability } 1 - r, \quad \\
        y_{i+1} \text{ with probability } r/2\\
        y_{i-1} \text{ with probability } r/2\\
    \end{cases}
\end{equation}
where $\xi$ is a standard Bernoulli random variable. It means that with probability $r/2$ the value $y_{i-1}$ is copied, with probability $r/2$ the value $y_{i+1}$ is copied and with probability  $1-r$, $y_i'$ is equal to a new Bernoulli random variable independent of the history.
The new value of a bit $y'_i$ can be determined first by deciding whether to copy the neighbors $y_{i-1}$ or $y_{i+1}$, and afterwards to generate a fresh new bit $\xi$. This is illustrated in Fig. \ref{fig:pi_to_y} (panel (a)).\\

The entire set of decisions to copy the neighboring bits can be represented by a graph.
So if one wants to sample the whole process $\hat\Lambda^{(L)}$, one can first sample the graph that will decide which bits will be copied, and then sample all the remaining random bits. Having this representation will be useful to eliminate the dependency on $a$, because the sampled graph is independent of the input. 
 $\hat\Lambda^{(L)}$ can be written as an expectation over all the random graphs $G$ to be chosen 

\begin{align}
    \hat\Lambda^{(L)} = \sum_G p(G) \:\hat\Lambda^{(L)}_G
\end{align}
where for a fixed graph $G$, $\hat\Lambda^{(L)}_G$ corresponds to the Markov process only dependent on the random bits. We also know that $\hat \pi$ is a stationary distribution, so 
\begin{align}
    \hat \pi  =  \hat\Lambda^{(L)}\: \hat\pi = \sum_G p(G) \:\hat\Lambda^{(L)}_G \hat\pi
\end{align}
We then use joint convexity (\cite{polyanskiy2025information} chapter 7) to upper bound the chi-square divergence as the expectation value over the random graph of the chi-square divergence considering only the random bits generated.

\begin{align}
    &\chi^2\left(\sum_G p(G) \: \hat\Lambda^{(L/2)}_G e_{y^{(a)}}\Bigg|\Bigg|\sum_G p(G) \:\hat\Lambda^{(L/2)}_G\hat \pi\right) \\&\leq \sum_G p(G) \:\chi^2\left(\hat\Lambda^{(L/2)}_G e_{y^{(a)}}\Big|\Big| \hat\Lambda^{(L/2)}_G\hat\pi\right)\\
    &= \EE_G\left[ \chi^2\left(\hat\Lambda^{(L/2)}_G e_{y^{(a)}}\Big|\Big| \hat\Lambda^{(L/2)}_G\hat\pi\right)\right]
\end{align}

The design error can then be upper bounded by 

\begin{align}
\label{eqn:design_error_graph_expectation}
    \varepsilon \leq \max_a \:\EE_G\left[ \chi^2\left(\hat\Lambda^{(L/2)}_G e_{y^{(a)}}\Big|\Big| \hat\Lambda^{(L/2)}_G\hat\pi\right)\right]
\end{align}

The $a$ basis is poorly suited to bounding the design error because it obscures how dependence on the initial configuration propagates. In the cumulative-parity basis, the decomposition into copy and refresh updates makes this dependence explicit and gives us a way to bound the error. Panels (b) and (c) of Fig.~\ref{fig:pi_to_y} illustrate the dynamics in the two bases.

\subsection{Convergence of the Markov chain in the cumulative parities basis.}
\label{subsec:convergence}

The goal of this section is to establish the final bound. We will completely eliminate the dependence on $a$ so it remains to bound the expectation value of a quantity only dependent on the chosen graph.

We will now focus on what is happening when the graph is chosen. The graph $G$ actually determines how the output distribution depends on the input $a$. Each generation of a new fresh random bit will erase the information from the input, so only the copying actions will make the output distribution depend on the input $a$.\\

\textbf{Reduced subspace of ancestor indices.}
We will define the set of \textsl{ancestors} of $G$ as the set of indices whose value will be copied from the beginning to the end of the process and we will denote this set $A_G$. If one represents $G$ as a tree, it would be the set of roots at the initial state. The output probability distribution $\hat\Lambda^{(L/2)}_G e_{y^{(a)}}$ will only depend on $a$ through the value of $y^{(a)}$ on the set of ancestors. It means that for any input probability distribution $\mu$, the distribution $\hat\Lambda^{(L/2)}_G \mu$ only depends on the marginal distribution of $\mu$ over the set of ancestors. The chi square divergence in Eq.\eqref{eqn:design_error_graph_expectation} can be upper bounded by the marginal of $\hat\pi$ on the set of ancestors of G, that we will note $\hat\pi_{A_G}$. This is formalized in lemma \ref{lemma:chi_square_bound_ancestors} and illustrated in panel (c) of Fig.~\ref{fig:pi_to_y}.\\

\begin{restatable}[]{lemma}{chiSquareBoundAncestors}
\label{lemma:chi_square_bound_ancestors}
    For a chosen graph $G$ with a set of ancestors $A_G$, we have
    \begin{align}
        \chi^2\left(\hat\Lambda^{(L/2)}_G e_{y^{(a)}}\Big|\Big| \hat\Lambda^{(L/2)}_G\hat\pi\right) \leq \frac{1}{\hat\pi_{A_G}(z^{(a)})} - 1
    \end{align}
    where $\hat\pi_{A_G}$ is the marginal of $\hat\pi$ over the set of ancestors.
\end{restatable}

The full proof is available in the Appendix \ref{app:chi_square_bound_ancestors}, we give here the main ideas. For a bitstring $y$ let $z$ be the substring on the set $A_G$ and $z'$ the substring on the complement, such that $y = (z, z')$ and we similarly define $(z^{(a)}, z'^{(a)})=y^{(a)}$. Since the output distribution only depends on $y^{(a)}$ through the value of $z^{(a)}$, we can write

\begin{align}
\chi^2\left(\hat\Lambda^{(L/2)}_G e_{y^{(a)}}\Big|\Big| \hat\Lambda^{(L/2)}_G\hat\pi\right) = \chi^2\left(\hat\Lambda^{(L/2)}_G\: e_{z^{(a)}}\Big|\Big| \hat\Lambda^{(L/2)}_G \hat\pi_{A_G}\right)
\end{align}
We made here a slight abuse of notation for clarity, because the distribution $\hat\pi_{A_G}$ is only defined over the set of ancestors, whereas $\hat\Lambda^{(L/2)}_G$ acts on the whole space of indices.\\

We then use the fact that the chi-square divergence satisfies a data processing inequality (\cite{polyanskiy2025information} chapter 7), which allows us to write 
\begin{align} \chi^2\left(\hat\Lambda^{(L/2)}_G\: e_{z^{(a)}}\Big|\Big| \hat\Lambda^{(L/2)}_G \hat\pi_{A_G}\right)
    &\leq \chi^2\left(\: e_{z^{(a)}}\Big|\Big|\:\hat\pi_{A_G}\right)\\
    &= \frac{1}{\hat\pi_{A_G}(z^{(a)})} - 1
\end{align}
\\

\textbf{Bounding the marginal by the size of the reduced space.}
We simplified the dependency on $a$ by upper bounding the error by the inverse of the marginal of the stationary distribution over the ancestors set. We will now eliminate completely the dependency on $a$ by finding an upper bound only dependent on the cardinality of the ancestors set $A_G$. This is lemma \ref{lemma:bound_marginal_ancestors}.

\begin{restatable}[]{lemma}{boundMarginalAncestors}
\label{lemma:bound_marginal_ancestors}
For all bitstrings $a$, and all graphs $G$ with a set of ancestors $A_G$, the marginal of the stationary distribution over the set of ancestors can be bounded by
\begin{align}
    \frac{1}{\hat\pi_{A_G}(z^{(a)})} \leq (1+c)^{|A_G|}
\end{align}
with $c = (q+1)^2/(q-1)^2$.

\end{restatable}

The detailed proof is available in the Appendix \ref{app:proof_bound_marginal_ancestors}, and we give the main ideas here.

Let $y$ be a bitstring and $\bar y^{i}$ equal to the bitstring where the index $i$ is flipped, we will note also $a^{(i)}$ the bitstring corresponding to $\bar y^{i}$. We have

\begin{align}
    \frac{\hat{\pi}(\bar y^{i})}{\hat{\pi}(y)} &= \frac{\pi(a^{(i)})}{\pi(a)} = \frac{\Tr(P_{a^{(i)}})}{\Tr(P_a)}\\&=\frac{(q+1)^{n-|a^{(i)}|}(q-1)^{|a^{(i)}|}}{(q+1)^{n-|a|}(q-1)^{|a|}}
\end{align}

When only $y_i$ is flipped, at most 2 bits of $a$ can be flipped, so $\big||a^{(i)}| - |a|\big| \leq 2 $. The ratio is minimized in the case where $|a^{(i)}| = |a|+2$, so 

\begin{align}
  \frac{(q+1)^{n-|a^{(i)}|}(q-1)^{|a^{(i)}|}}{(q+1)^{n-|a|}(q-1)^{|a|}} \geq \frac{(q-1)^2}{(q+1)^2} = \frac{1}{c}
\end{align}

We show in the Appendix that taking the marginal over $A_G$ preserves this bound and we have
\begin{equation}
    \frac{\hat{\pi}_{A_G}(\bar z^{i})}{\hat{\pi}_{A_G}(z)} \geq \frac{1}{c}
\end{equation}

We can extend this argument to the case where $D$ indices in $A_G$ are flipped, and if we note $z^D$ the bitstring obtained, we have
\begin{align}
    \frac{\hat{\pi}_{A_G}(z^D)}{\hat{\pi}_{A_G}(z)} \geq \frac{1}{c^{D}}
\end{align}

Let us fix a bitstring $z^{(a)}$, we can group all other bitstrings $w$ by their Hamming distance to $z^{(a)}$ (noted $d(w, z^{(a)})$), and we have by the sum of total probabilities,

\begin{align}
    1 &= \sum_{w\in \{0, 1\}^{|A_G|}} \hat \pi_{A_G}(w)\\
    &\leq \sum_{w\in \{0, 1\}^{|A_G|}} c^{d(w, z^{(a)})}\:\hat \pi_{A_G}(z^{(a)})\\
    &= (1+c)^{|A_G|}\: \hat \pi_{A_G}(z^{(a)})
\end{align}
This gives us lemma \ref{lemma:bound_marginal_ancestors}.\\

\textbf{Final bound by counting the number of ancestors.}
It remains to bound $\EE_G[(1+c)^{|A_G|}]$, as stated in Lemma~\ref{lemma:bound_ancestors_count}. The argument uses the fact that each update erases information at the updated site with probability bounded below by a constant. Consequently, the probability that an initial site remains an ancestor decays exponentially with circuit depth. Panel (d) of Fig.~\ref{fig:pi_to_y} illustrates this loss of information, with only a few blue paths carrying information from the initial configuration to the final layer.

\begin{restatable}[]{lemma}{boundAncestorsCount}
\label{lemma:bound_ancestors_count}
The expectation value of $(1+c)^{|A_G|}$ over the random graphs can be upper bounded as
\begin{align}
    \EE_G[(1+c)^{|A_G|}-1] \leq (1+c\:r^L)^{n/2}-1
\end{align}
\end{restatable}
The detailed proof is available in the Appendix \ref{app:proof_bound_ancestors_count}, and we give the main ideas here.

We first expand it
\begin{align}
    \EE_G[(1+c)^{|A_G|}-1]  &=\sum_{k=1}^{n} \EE_G\left[ \binom{|A_G|}{k}\right]c^k
\end{align}

 We then express $\EE_G\left[ \displaystyle\binom{|A_G|}{k}\right]$ as a sum over all subsets of indices of size $k$ of the probability that all elements of this subset become ancestors. 

\begin{align}
    &\EE_G\left[ \binom{|A_G|}{k}\right]\\
    &= \sum_{S \subset [n],\: |S|=k} \EE_G\left[\mathbbm{1}(\text{all elements of }S \text{ are ancestors}) \right]\\
    &=\sum_{S \subset [n],\: |S|=k} \PP(\text{all elements of }S \text{ are ancestors})
\end{align}

Now let us consider a subset $S$ of indices with size $k$. We can prove that the probability that they become ancestors after $k$ layers can be upper bounded by $r^{kL}$, and we have

\begin{align}
    &\EE_G\left[ \binom{|A_G|}{k}\right]\\
    &=\sum_{S \subset [n],\: |S|=k} \PP(\text{all elements of }S \text{ are ancestors})\\
    &\leq \binom{n}{k} r^{kL}
\end{align}

In the Appendix, we show that this bound can actually be improved by

\begin{align}
    \EE_G\left[ \binom{|A_G|}{k}\right] \leq \binom{n/2}{k} r^{kL}
\end{align}

 We then simply replace this upper bound into the expansion

 \begin{align}
    \EE_G[(1+c)^{|A_G|}-1] &\leq \sum_{k=1}^{n} \binom{n/2}{k} r^{kL}\:c^k\\
    &= (1+c\:r^L)^{n/2}-1
\end{align}

\section{Discussion and outlook}

In this work, we settled the open question raised in
Ref.~\cite{schuster2025random} for unitary $2$-designs, proving the
conjecture of Ref.~\cite{belkin2025apparentuniversalbehaviorsecond}.
Standard brickwork circuits, arguably one of the simplest and most widely
studied models of local quantum dynamics, achieve the optimal
logarithmic-depth scaling for relative-error approximate unitary
$2$-designs. We also provided a formalization in Lean 4 of our result.
Our result also improves the best known CNOT-depth bound for
relative-error approximate unitary $2$-designs on a nearest-neighbour
qubit chain without ancillas. As detailed in
Appendix~\ref{app:applications}, our bound approximately halves the
leading depth cost relative to the compiled block construction
of Refs.~\cite{schuster2025random,maslov2023cnot}. Such an improvement
can significantly reduce the experimental requirements to realize approximate 2-designs. Under local
depolarizing noise, the number of repeated circuit executions
required by broad classes of quantum error-mitigation protocols
grows exponentially with depth \cite{takagi2023universal}.
For a fixed fault-tolerant implementation, fewer logical layers
yield proportionally fewer rounds of error correction
\cite{litinski2019game}.

At a technical level, our proof connects quantum design formation
to classical mixing. In cumulative-parity coordinates, the
second-moment dynamics becomes a local spin process whose loss
of memory controls the relative design error. 
An important open question is whether this approach
can establish logarithmic-depth convergence for higher moments
($k>2$), and how the convergence changes in higher spatial
dimensions ($D>1$).

Designs over other groups raise further questions. Recent no-go
results rule out sublinear-depth $2$-designs over the orthogonal,
symplectic, and matchgate groups in one dimension
\cite{grevink2025will,west2026no}. With all-to-all connectivity,
an open question is whether correlated choices of local gates
can produce logarithmic-depth orthogonal or symplectic
$2$-designs. For matchgates, it remains to establish whether the
logarithmic-depth constructions known for $k=2,3$
\cite{west2026strong} can be extended to every fixed $k>3$.
For passive bosonic linear optics, it remains open to determine the depth needed to reproduce the multiphoton statistics
of Haar-random mode transformations with relative-error guarantees,
and how this depth depends on photon number and on whether the
modes couple locally or all to all.

\textit{\textbf{Added note.}} Right before submitting this work, the authors were made aware of the independent manuscript \textit{Unstructured Random Circuits Form Unitary Designs Quickly}~\cite{Li2026unstructured}. In our work we focus on the convergence of brickwork circuits to $2$-designs for qudits, while in the concurrent work the author solves the question for $k$-designs and qubits for brickwork and all-to-all circuits.  \\

\section*{Code availability}

The formalization code is available at \href{https://github.com/teng10/brickwork2design}{https://github.com/teng10/brickwork2design}\\

A backup is also available at \href{https://github.com/Slimane33/brickwork2design-copy}{https://github.com/Slimane33/brickwork2design-copy}

\section*{AI usage statement}
The authors acknowledge the use of AI tools (ChatGPT, Claude) to assist the derivation of the technical results, searching the literature, and writing the formalization code, in particular thanks to the ChatGPT for academic researchers program.
The authors initially worked on this problem without AI assistance but did not obtain the desired result. When provided with a comprehensive account of the authors’ previous explorations, the AI completed key steps of the proof and suggested additional technical ingredients, including the
use of the cumulative-parity basis. At the time the result was obtained, the AI provided little substantive assistance when prompted with only the high-level ideas.
The manuscript was written without AI except for minor assistance in the wording and syntax.
The authors bear all responsibility for the content.

\section*{Acknowledgements}
S.T. acknowledges support of the NCCR MARVEL, a National Centre of Competence in Research, fundedby the Swiss National Science Foundation (grant number 205602).
Y.T. acknowledges support
from NCCR Spin funded by the SNF (Grant No. 565785).
R.P. acknowledges the support of the SNF Quantum Flagship Replacement Scheme (Grant No.~215933).
AA acknowledges support from
the European Union’s Horizon Europe research and innovation programme under the Marie Skłodowska-Curie
grant agreement No. 101282902 (PROQSY). AA and ZH acknowledge support  and from the
Sandoz Family Foundation–Monique de Meuron program
for Academic Promotion.

\bibliography{refs}

@article{Deneris2025,
   title={Exact spectral gaps of random one-dimensional quantum circuits},
   volume={112},
   ISSN={2469-9934},
   url={http://dx.doi.org/10.1103/8p5j-mxhh},
   DOI={10.1103/8p5j-mxhh},
   number={6},
   journal={Physical Review A},
   publisher={American Physical Society (APS)},
   author={Deneris, Andrew E. and Bermejo, Pablo and Braccia, Paolo and Cincio, Lukasz and Cerezo, M.},
   year={2025},
   month=dec }

@article{glauber1963time,
  title={Time-dependent statistics of the Ising model},
  author={Glauber, Roy J},
  journal={Journal of mathematical physics},
  volume={4},
  number={2},
  pages={294--307},
  year={1963},
  publisher={American Institute of Physics}
}

@article{laracuente2025quantum,
  title={Quantum relative entropy decay composition yields shallow, unstructured k-designs},
  author={Laracuente, Nicholas},
  journal={arXiv preprint arXiv:2510.08537},
  year={2025}
}

@article{heinrich2025anticoncentrationalmostneed,
  title={Anticoncentration is (almost) all you need},
  author={Heinrich, Markus and Haferkamp, Jonas and Roth, Ingo and Helsen, Jonas},
  journal={Physical Review Letters},
  volume={137},
  number={5},
  pages={050601},
  year={2026},
  publisher={APS}, 
}

@misc{belkin2025apparentuniversalbehaviorsecond,
      title={Apparent Universal Behavior in Second Moments of Random Quantum Circuits}, 
      author={Daniel Belkin and James Allen and Bryan K. Clark},
      year={2025},
      eprint={2510.23726},
      archivePrefix={arXiv},
      primaryClass={quant-ph},
      url={https://arxiv.org/abs/2510.23726}, 
}

@article{mele2024introduction,
  title={Introduction to Haar measure tools in quantum information: A beginner's tutorial},
  author={Mele, Antonio Anna},
  journal={Quantum},
  volume={8},
  pages={1340},
  year={2024},
  publisher={Verein zur F{\"o}rderung des Open Access Publizierens in den Quantenwissenschaften}
}

@article{brandao2016local,
  title={Local random quantum circuits are approximate polynomial-designs},
  author={Brandao, Fernando GSL and Harrow, Aram W and Horodecki, Micha{\l}},
  journal={Communications in Mathematical Physics},
  volume={346},
  number={2},
  pages={397--434},
  year={2016},
  publisher={Springer}
}

@article{grevink2025will,
  title={Will it glue? On short-depth designs beyond the unitary group},
  author={Grevink, Lorenzo and Haferkamp, Jonas and Heinrich, Markus and Helsen, Jonas and Hinsche, Marcel and Schuster, Thomas and Zimbor{\'a}s, Zolt{\'a}n},
  journal={arXiv preprint arXiv:2506.23925},
  year={2025}
}

@article{fisher2023random,
  title={Random quantum circuits},
  author={Fisher, Matthew PA and Khemani, Vedika and Nahum, Adam and Vijay, Sagar},
  journal={Annual Review of Condensed Matter Physics},
  volume={14},
  number={1},
  pages={335--379},
  year={2023},
  publisher={Annual Reviews}
}

@article{knill2008randomized,
  title={Randomized benchmarking of quantum gates},
  author={Knill, Emanuel and Leibfried, Dietrich and Reichle, Rolf and Britton, Joe and Blakestad, R Brad and Jost, John D and Langer, Chris and Ozeri, Roee and Seidelin, Signe and Wineland, David J},
  journal={Physical Review A—Atomic, Molecular, and Optical Physics},
  volume={77},
  number={1},
  pages={012307},
  year={2008},
  publisher={APS}
}

@article{bouland2019complexity,
  title={On the complexity and verification of quantum random circuit sampling},
  author={Bouland, Adam and Fefferman, Bill and Nirkhe, Chinmay and Vazirani, Umesh},
  journal={Nature Physics},
  volume={15},
  number={2},
  pages={159--163},
  year={2019},
  publisher={Nature Publishing Group UK, London}
}

@article{bravyi20226,
  title={6-qubit optimal Clifford circuits},
  author={Bravyi, Sergey and Latone, Joseph A and Maslov, Dmitri},
  journal={npj Quantum Information},
  volume={8},
  number={1},
  pages={79},
  year={2022},
  publisher={Nature Publishing Group UK, London}
}

@article{dalzell2024random,
  title={Random Quantum Circuits Transform Local Noise into Global White Noise: AM Dalzell, N. Hunter-Jones, FGSL Brand{\~a}o},
  author={Dalzell, Alexander M and Hunter-Jones, Nicholas and Brand{\~a}o, Fernando GSL},
  journal={Communications in Mathematical Physics},
  volume={405},
  number={3},
  pages={78},
  year={2024},
  publisher={Springer}
}

@book{polyanskiy2025information,
  title={Information theory: From coding to learning},
  author={Polyanskiy, Yury and Wu, Yihong},
  year={2025},
  publisher={Cambridge university press}
}

@article{maslov2023cnot,
  title={CNOT circuits need little help to implement arbitrary Hadamard-free Clifford transformations they generate},
  author={Maslov, Dmitri and Yang, Willers},
  journal={npj Quantum Information},
  volume={9},
  number={1},
  pages={96},
  year={2023},
  publisher={Nature Publishing Group UK, London}
}

@article{piroli2020random,
  title={A random unitary circuit model for black hole evaporation},
  author={Piroli, Lorenzo and S{\"u}nderhauf, Christoph and Qi, Xiao-Liang},
  journal={Journal of High Energy Physics},
  volume={2020},
  number={4},
  pages={63},
  year={2020},
  publisher={Springer}
}

@article{nahum2017quantum,
  title={Quantum entanglement growth under random unitary dynamics},
  author={Nahum, Adam and Ruhman, Jonathan and Vijay, Sagar and Haah, Jeongwan},
  journal={Physical Review X},
  volume={7},
  number={3},
  pages={031016},
  year={2017},
  publisher={APS}
}

@article{roberts2017chaos,
  title={Chaos and complexity by design},
  author={Roberts, Daniel A and Yoshida, Beni},
  journal={Journal of High Energy Physics},
  volume={2017},
  number={4},
  pages={1--64},
  year={2017},
  publisher={Springer}
}

@article{elben2023randomized,
  title={The randomized measurement toolbox},
  author={Elben, Andreas and Flammia, Steven T and Huang, Hsin-Yuan and Kueng, Richard and Preskill, John and Vermersch, Beno{\^\i}t and Zoller, Peter},
  journal={Nature Reviews Physics},
  volume={5},
  number={1},
  pages={9--24},
  year={2023},
  publisher={Nature Publishing Group UK, London}
}

@article{google2025observation,
  author = {Google Quantum AI and Collaborators},
  title={Observation of constructive interference at the edge of quantum ergodicity},
  journal={Nature},
  volume={646},
  number={8086},
  pages={825--830},
  year={2025},
  publisher={Nature Publishing Group UK, London}
}

@article{allen2024conditional,
  title={Conditional t-independent spectral gap for random quantum circuits and implications for t-design depths},
  author={Allen, James and Belkin, Daniel and Clark, Bryan K},
  journal={arXiv preprint arXiv:2411.13739},
  year={2024}
}

@misc{lee2026autoformalizationhaarmeasuretools,
      title={An autoformalization of Haar measure tools in quantum information using Lean}, 
      author={Melody Lee and Yanting Teng},
      year={2026},
      eprint={2612.23385},
      archivePrefix={arXiv},
      primaryClass={quant-ph},
      url={https://arxiv.org/abs/2612.23385}, 
}

@article{maccluer2000many,
  title={The many proofs and applications of Perron’s theorem},
  author={MacCluer, Charles R},
  journal={Siam Review},
  volume={42},
  number={3},
  pages={487--498},
  year={2000},
  publisher={SIAM}
}

@article{hunter2019unitary,
  title={Unitary designs from statistical mechanics in random quantum circuits},
  author={Hunter-Jones, Nicholas},
  journal={arXiv preprint arXiv:1905.12053},
  year={2019}
}

@article{ambainis2009nonmalleable,
  title={Nonmalleable encryption of quantum information},
  author={Ambainis, Andris and Bouda, Jan and Winter, Andreas},
  journal={Journal of Mathematical Physics},
  volume={50},
  number={4},
  year={2009},
  publisher={AIP Publishing}
}

@article{ananth2024simultaneous,
  title={Simultaneous haar indistinguishability with applications to unclonable cryptography},
  author={Ananth, Prabhanjan and Kaleoglu, Fatih and Yuen, Henry},
  journal={arXiv preprint arXiv:2405.10274},
  year={2024}
}

@inproceedings{molina2012optimal,
  title={Optimal counterfeiting attacks and generalizations for Wiesner’s quantum money},
  author={Molina, Abel and Vidick, Thomas and Watrous, John},
  booktitle={Conference on Quantum Computation, Communication, and Cryptography},
  pages={45--64},
  year={2012},
  organization={Springer}
}

@article{hayden2007black,
  title={Black holes as mirrors: quantum information in random subsystems},
  author={Hayden, Patrick and Preskill, John},
  journal={Journal of high energy physics},
  volume={2007},
  number={09},
  pages={120--120},
  year={2007}
}

@article{arute2019quantum,
  title={Quantum supremacy using a programmable superconducting processor},
  author={Arute, Frank and Arya, Kunal and Babbush, Ryan and Bacon, Dave and Bardin, Joseph C and Barends, Rami and Biswas, Rupak and Boixo, Sergio and Brandao, Fernando GSL and Buell, David A and others},
  journal={nature},
  volume={574},
  number={7779},
  pages={505--510},
  year={2019},
  publisher={Nature Publishing Group UK, London}
}

@article{huang2020predicting,
  title={Predicting many properties of a quantum system from very few measurements},
  author={Huang, Hsin-Yuan and Kueng, Richard and Preskill, John},
  journal={Nature Physics},
  volume={16},
  number={10},
  pages={1050--1057},
  year={2020},
  publisher={Nature Publishing Group UK, London}
}

@article{heinrich2022randomized,
  title={Randomized benchmarking with random quantum circuits},
  author={Heinrich, Markus and Kliesch, Martin and Roth, Ingo},
  journal={arXiv preprint arXiv:2212.06181},
  year={2022}
}

@article{derbyshire2020randomized,
  title={Randomized benchmarking in the analogue setting},
  author={Malo, J Yago and Daley, AJ},
  journal={Quantum Science \& Technology},
  volume={5},
  number={3},
  pages={034001},
  year={2020},
  publisher={IOP Publishing}
}

@article{Nakata2021Exactdesigns,
  title = {Quantum Circuits for Exact Unitary $t$-Designs and Applications to Higher-Order Randomized Benchmarking},
  author = {Nakata, Yoshifumi and Zhao, Da and Okuda, Takayuki and Bannai, Eiichi and Suzuki, Yasunari and Tamiya, Shiro and Heya, Kentaro and Yan, Zhiguang and Zuo, Kun and Tamate, Shuhei and Tabuchi, Yutaka and Nakamura, Yasunobu},
  journal = {PRX Quantum},
  volume = {2},
  issue = {3},
  pages = {030339},
  numpages = {35},
  year = {2021},
  month = {Sep},
  publisher = {American Physical Society},
  doi = {10.1103/PRXQuantum.2.030339},
  url = {https://link.aps.org/doi/10.1103/PRXQuantum.2.030339}
}

@article{schuster2025random,
  title={Random unitaries in extremely low depth},
  author={Schuster, Thomas and Haferkamp, Jonas and Huang, Hsin-Yuan},
  journal={Science},
  volume={389},
  number={6755},
  pages={92--96},
  year={2025},
  publisher={American Association for the Advancement of Science}
}

@article{harrow2009random,
  title={Random quantum circuits are approximate 2-designs},
  author={Harrow, Aram W and Low, Richard A},
  journal={Communications in Mathematical Physics},
  volume={291},
  number={1},
  pages={257--302},
  year={2009},
  publisher={Springer}
}

@article{dalzell2022random,
  title={Random quantum circuits anticoncentrate in log depth},
  author={Dalzell, Alexander M and Hunter-Jones, Nicholas and Brand{\~a}o, Fernando GSL},
  journal={PRX Quantum},
  volume={3},
  number={1},
  pages={010333},
  year={2022},
  publisher={APS}
}

@article{du2026low,
  title={Low-depth random unitaries without ancillae},
  author={Du, Zhenyu and Cheng, Siyuan and Ma, Xiongfeng},
  journal={arXiv preprint arXiv:2609.06528},
  year={2026}
}

@article{west2026no,
  title={No-go theorems for sublinear-depth group designs},
  author={West, Maxwell and Garc{\'\i}a-Mart{\'\i}n, Diego and Diaz, NL and Cerezo, M and Larocca, Martin},
  journal={Nature Communications},
  volume={17},
  number={1},
  pages={11291},
  year={2026},
  publisher={Nature Publishing Group UK, London}
}

@InProceedings{laracuente2025approximate,
  author =	{LaRacuente, Nicholas and Leditzky, Felix},
  title =	{{Approximate Unitary k-Designs from Shallow, Low-Communication Circuits}},
  booktitle =	{16th Innovations in Theoretical Computer Science Conference (ITCS 2025)},
  pages =	{69:1--69:2},
  series =	{Leibniz International Proceedings in Informatics (LIPIcs)},
  ISBN =	{978-3-95977-361-4},
  ISSN =	{1868-8969},
  year =	{2025},
  volume =	{325},
  editor =	{Meka, Raghu},
  publisher =	{Schloss Dagstuhl -- Leibniz-Zentrum f{\"u}r Informatik},
  address =	{Dagstuhl, Germany},
  URL =		{https://drops.dagstuhl.de/entities/document/10.4230/LIPIcs.ITCS.2025.69},
  URN =		{urn:nbn:de:0030-drops-226974},
  doi =		{10.4230/LIPIcs.ITCS.2025.69}
}

@article{haferkamp2022random,
  title={Random quantum circuits are approximate unitary $t$-designs in depth $\mathcal{O}(nt^{5+o(1)})$},
  author={Haferkamp, Jonas},
  journal={Quantum},
  volume={6},
  pages={795},
  year={2022},
  publisher={Verein zur F{\"o}rderung des Open Access Publizierens in den Quantenwissenschaften}
}

@article{turkeshi2025magic,
  title={Magic spreading in random quantum circuits},
  author={Turkeshi, Xhek and Tirrito, Emanuele and Sierant, Piotr},
  journal={Nature Communications},
  volume={16},
  number={1},
  pages={2575},
  year={2025},
  publisher={Nature Publishing Group UK, London}
}

@article{harrow2023approximate,
  title={Approximate Unitary t-Designs by Short Random Quantum Circuits Using Nearest-Neighbor and Long-Range Gates: AW Harrow, S. Mehraban},
  author={Harrow, Aram W and Mehraban, Saeed},
  journal={Communications in Mathematical Physics},
  volume={401},
  number={2},
  pages={1531--1626},
  year={2023},
  publisher={Springer}
}

@misc{belkin2025absencecensoringinequalitiesrandom,
      title={Absence of censoring inequalities in random quantum circuits}, 
      author={Daniel Belkin and James Allen and Bryan K. Clark},
      year={2025},
      eprint={2502.15995},
      archivePrefix={arXiv},
      primaryClass={quant-ph},
      url={https://arxiv.org/abs/2502.15995}, 
}

@article{takagi2023universal,
  title={Universal sampling lower bounds for quantum error mitigation},
  author={Takagi, Ryuji and Tajima, Hiroyasu and Gu, Mile},
  journal={Physical review letters},
  volume={131},
  number={21},
  pages={210602},
  year={2023},
  publisher={APS}
}

@article{litinski2019game,
  title={A game of surface codes: Large-scale quantum computing with lattice surgery},
  author={Litinski, Daniel},
  journal={Quantum},
  volume={3},
  pages={128},
  year={2019},
  publisher={Verein zur F{\"o}rderung des Open Access Publizierens in den Quantenwissenschaften}
}

@article{west2026strong,
  title={Strong matchgate designs in nearly optimal depth},
  author={West, Maxwell and Cerezo, M and Larocca, Martin},
  journal={arXiv preprint arXiv:2609.26677},
  year={2026}
}

@article{matsumoto2013weingarten,
  author  = {Matsumoto, Sho},
  title   = {Weingarten calculus for matrix ensembles associated with compact symmetric spaces},
  journal = {Random Matrices: Theory and Applications},
  volume  = {2},
  number  = {2},
  pages   = {1350001},
  year    = {2013},
  doi     = {10.1142/S2010326313500019}
}

@article{cox2016cutoff,
  title={Cutoff for the noisy voter model},
  author={Cox, J Theodore and Peres, Yuval and Steif, Jeffrey E},
  journal={The Annals of Applied Probability},
  pages={917--932},
  year={2016},
  publisher={JSTOR}
}

@article{Li2026unstructured,
  title={Unstructured Random Circuits Form Unitary Designs Quickly},
  author={Zhi Li},
  journal={arXiv preprint arXiv:2612.28380},
  year={2026}
}
\onecolumngrid
\appendix
\clearpage

\tableofcontents

\newpage
\section{Table of notations}
\label{app:notations}

\begin{table}[h!]
    \centering
    \caption{Summary of notations}
    \label{tab:notation}
    \vspace{.4em}
    \footnotesize
    \ifdim\textheight<600pt
        \renewcommand{\arraystretch}{1.04}
    \else
        \renewcommand{\arraystretch}{1.10}
    \fi
    \begin{tabular}{@{}m{.20\linewidth}
        >{\raggedright\arraybackslash}m{\dimexpr.80\linewidth-2\tabcolsep\relax}@{}}
        \toprule
        \textbf{Symbol} & \textbf{Description} \\
        \midrule
        \multicolumn{2}{@{}l}{\textit{Brickwork circuits and moment channels}} \\
        $q$ & Local dimension of each qudit \\
        $n$ & Number of qudits, assumed even \\
        $i$ & Site index along the chain \\
        $L$ & Number of even--odd layer pairs following the initial odd layer \\
        $\Phi_{\mathcal{E}}$ &
            Second moment channel
            $\mathbb{E}_{U\sim\mathcal{E}}\!\left[U^{\otimes 2}
            (\cdot)\,(U^{\dagger})^{\otimes 2}\right]$ \\
        $\Phi_{\text{Haar}}$ & Second moment channel for Haar measure on $\mathrm{U}(q^n)$ \\
        $\Phi_{i,i+1}$ & Second moment channel of a Haar gate on sites $i$ and $i+1$ \\
        $\Phi_{\text{odd}}$ & Second moment channel of one odd layer \\
        $\Phi_{\text{even}}$ & Second moment channel of one even layer \\
        $\Phi^{(L)}$ & Second moment channel of the full $(2L+1)$-layer circuit \\
        $\varepsilon$ & Relative unitary $2$-design error \\
        \addlinespace[.8em]
        \multicolumn{2}{@{}l}{\textit{Bitstrings and the two-copy basis}} \\
        $a,b,x$ & Bitstrings in $\{0,1\}^n$ indexing basis elements \\
        $a_i$ & Bit at site $i$ in $a$ \\
        $|a|$ & Hamming weight of $a$ \\
        $\mathbbm{1}$ & Identity on the two copies of one qudit \\
        $F$ & Operator that swaps the two copies of one qudit \\
        $P_a$ & $\bigotimes_{i=1}^{n}\bigl(\mathbbm{1}+(-1)^{a_i}F\bigr)$ \\
        $\Pi_a$ & Trace-normalized operator $P_a/\operatorname{Tr}(P_a)$ \\
        $e_a$ & Standard basis vector of $\mathbb{R}^{2^n}$ indexed by $a$ \\
        \addlinespace[.8em]
        \multicolumn{2}{@{}l}{\textit{Transition probabilities and stationary distribution}} \\
        $\alpha$ & $(q+1)^2/[2(q^2+1)]$ \\
        $\beta$ &  $(q-1)^2/[2(q^2+1)]$ \\
        $\Lambda_{\text{odd}}$ & Transition matrix of one odd layer in the $\{\Pi_a\}$ basis \\
        $\Lambda_{\text{even}}$ & Transition matrix of one even layer in the $\{\Pi_a\}$ basis \\
        
        $\Lambda^{(L)}$ & Transition matrix of $\Phi^{(L)}$ in the $\{\Pi_a\}$ basis \\
        $\pi$ & Stationary law in each parity sector, $\pi(a)\propto\operatorname{Tr}(P_a)$ \\
        $\chi^2(\cdot\Vert\cdot)$ &
            Chi-square divergence
            $\chi^2(\mu\Vert\nu)=\sum_{x:\,\nu(x)>0}
            \frac{(\mu(x)-\nu(x))^2}{\nu(x)}$  \\
        \addlinespace[.8em]
        \multicolumn{2}{@{}l}{\textit{Cumulative parities}} \\
        $y=y^{(a)}$ & Bitstring of cumulative parities of $a$ \\
        $y_i$ & $y_i=\sum_{j=1}^i a_j\bmod 2$, with $y_0=0$ \\
        $\oplus$ & Boolean addition \\
        $\widehat{\Lambda}$ & Transition matrix in the $y$ basis,
            $\widehat{\Lambda}_{y^{(a)},y^{(b)}}=\Lambda_{ab}$ \\
        $\widehat{\pi}$ & Stationary distribution in the $y$ basis, $\widehat{\pi}(y^{(a)})=\pi(a)$ \\
        $r$ & $\alpha-\beta=2q/(q^2+1)$ \\
        \addlinespace[.8em]
        \multicolumn{2}{@{}l}{\textit{Random graph and ancestors}} \\
        $G,\ \mathbb{E}_G$ & Random graph of copying decisions and expectation over $G$ \\
        $\widehat{\Lambda}^{(L)}_G$ & Transition matrix for fixed $G$, averaged over fresh random bits \\
        $A_G$ & Ancestor set, set of indices that get copied from the beginning to the end \\
        $z^{(a)}$ & Restriction of $y^{(a)}$ to the ancestor set $A_G$ \\
        $\widehat{\pi}_{A_G}$ & Marginal of $\widehat{\pi}$ on the coordinates in $A_G$ \\
        $c$ &  $(q+1)^2/(q-1)^2$  \\
        \bottomrule
    \end{tabular}
\end{table}

\newpage
\section{Preliminaries}

\subsection{Design error}
\label{app:design_error}

If our random ensemble is only composed of local Haar random gates, $\Phi_{\mathcal{E}}$ can be expressed in the local permutation basis $\{\mathbbm{1}, F\}^{\otimes n}$ via Schur-Weyl duality, where $F$ is the flip operator. To quantify the convergence to a unitary 2-design, we analyze the relative error $\varepsilon$ with respect to the Haar measure. The problem of bounding this error for all positive semi-definite operators can be simplified by transforming to the basis of mutually orthogonal scaled projectors defined by a bitstring $a\in \{0, 1\}^n$. 

\begin{equation}
    P_a = \bigotimes_{i=1}^n (\mathbbm{1} + (-1)^{a_i}F) 
\end{equation}
We also note their normalized counterparts

\begin{equation}
    \Pi_a = \frac{P_a}{\Tr(P_a)}
\end{equation}

These scaled projectors satisfy the following equalities

\begin{align}
    P_a\:P_b &= 2^n \delta_{ab}\: P_a\\
    P_a \: F^{\otimes n}&= (-1)^{|a|}P_a\\
    \Tr(P_a) &= \Prod_{i=1}^n (q^2 + (-1)^{a_i}\:q) = q^n\:\prod_{i=1}^n (q + (-1)^{a_i}) \\
    &= q^n\:(q+1)^{n-|a|}\:(q-1)^{|a|}
\end{align}
Indeed, we have $(\mathbbm{1} + F)^2 = \mathbbm{1}^2 + 2F +F^2 = \mathbbm{1} + 2F +\mathbbm{1} = 2(\mathbbm{1} + F)$, and similarly $(\mathbbm{1} - F)^2 = 2\:(\mathbbm{1}- F)$. Furthermore, $(\mathbbm{1} + F)(\mathbbm{1} - F) = \mathbbm{1}^2 - F^2 = 0$, and we also have $(\I + F)F = (\I+F)$ and $(\I-F)F = F - \I = (-1)(\I-F)$. We apply these identities to each site.

We then also have
\begin{align}
\label{eqn:prod_pi_ab}
    \Pi_a\Pi_b &= \frac{2^n \delta_{ab}\: P_a}{\Tr(P_a)^2}\\
    \Tr(\Pi_a^2)&= \frac{2^n}{\Tr(P_a)}
\end{align}

We have the following useful identities
\begin{align}
    \Tr(\Pi_a) &= 1\\
    \Tr(\Pi_a\: F^{\otimes n}) &= (-1)^{|a|}
\end{align}

This reduction allows the distance to be computed via a finite maximization over the basis elements  

\begin{equation}
\label{eqn:design_error_projection_app}
\varepsilon = \max_{a,b} \frac{|\Tr(P_a(\Phi_{\mathcal{E}} - \Phi_{\text{Haar}})(P_b))|}{\Tr(P_a \Phi_{\text{Haar}}(P_b))}.
\end{equation}

It was proven by \cite{heinrich2025anticoncentrationalmostneed, belkin2025apparentuniversalbehaviorsecond}, we give here the justification for completeness. We will show that for $\varepsilon$ satisfying Eq.~\eqref{eqn:design_error_projection_app}, we can decompose $\Phi_{\mathcal{E}} - (1 - \epsilon)\Phi_{\text{Haar}}$ and  $ (1 + \epsilon)\Phi_{\text{Haar}} - \Phi_{\mathcal{E}}$ as a sum of completely positive operators.\\

For every $a$ and $b$, the map 
\begin{equation}
    M_{ab}(X) = \Tr(P_b\:X)P_a
\end{equation}
is completely positive. To see this, we will compute the Choi matrix. The Choi matrix can be computed as

\begin{align}
    J(M_{ab}) &= \sum_{i, j} M_{ab}(|i\rangle\langle j|)\: \otimes|i\rangle\langle j|\\
    &= P_a \otimes \sum_{i, j}\langle j|P_b|i\rangle\:|i\rangle\langle j|\\
    &= P_a \otimes P_b^{\top}
\end{align}

$P_a$ and $P_b$ are scaled projectors, therefore they are positive, so the Choi matrix of $M_{ab}$ is positive. Therefore $M_{ab}$ is a completely positive map.\\

The circuit begins and ends with a complete odd Haar layer. Its moment channel is an orthogonal projection whose image is contained in $\operatorname{span}(\{\I,F\}^{\otimes n})$. Consequently, the circuit moment channel and the global Haar moment channel admit the following expansions.

\begin{align}
    \Phi_{\mathcal{E}}(X) &= \sum_{a, b} c_{ab} \: \Tr(P_b\;X)P_a\\
    \Phi_{\text{Haar}}(X) &=\sum_{a, b} h_{ab} \: \Tr(P_b\;X)P_a     
\end{align}
where $c_{ab}$ are coefficients.

And because all operators $P_a$ are mutually orthogonals, we have
\begin{equation}
    \Tr(P_b\; \Phi_{\mathcal{E}}(P_a)) = c_{ba}\:\Tr(P_a^2)\Tr(P_b^2)
\end{equation}

If for all $a, b$, we have  $\displaystyle\frac{|\Tr(P_a(\Phi_{\mathcal{E}} - \Phi_{\text{Haar}})(P_b))|}{\Tr(P_a \Phi_{\text{Haar}}(P_b))} \leq \varepsilon$, then

\begin{align}
    -\varepsilon\leq&\:\:\frac{\Tr(P_a(\Phi_{\mathcal{E}} - \Phi_{\text{Haar}})(P_b))}{\Tr(P_a \Phi_{\text{Haar}}(P_b))} \leq \varepsilon\\
    (1-\varepsilon)\:\Tr(P_a \Phi_{\text{Haar}}(P_b))\leq&\:\:\Tr(P_b\; \Phi_{\mathcal{E}}(P_a))\:\:\leq (1 + \varepsilon)\:\Tr(P_a \Phi_{\text{Haar}}(P_b))\\
    (1-\varepsilon) h_{ba} \leq&\:\: c_{ba} \leq (1 + \varepsilon) h_{ba}
\end{align}

Then it means that

\begin{align}
    (1 + \varepsilon)\Phi_{\text{Haar}} - \Phi_{\mathcal{E}} = \sum_{a, b} ((1 + \varepsilon) h_{ab} - c_{ab})\:M_{ab}
\end{align}

is a sum of completely positive operators because $(1 + \varepsilon) h_{ab} - c_{ab} \geq 0$, so $((1 + \varepsilon) h_{ab} - c_{ab})\:M_{ab}$ is completely positive. The same is true for $\Phi_{\mathcal{E}} - (1 - \varepsilon)\Phi_{\text{Haar}}$.

If $\Phi_{\mathcal{E}} - \Phi_{\text{Haar}}$ is assumed to be a positive semi-definite superoperator, this expression further simplifies to a maximization over the diagonal terms \cite{heinrich2025anticoncentrationalmostneed, belkin2025apparentuniversalbehaviorsecond}:
\begin{equation}
\varepsilon = \max_{a} \frac{|\Tr(P_a(\Phi_{\mathcal{E}} - \Phi_{\text{Haar}})(P_a))|}{\Tr(P_a \Phi_{\text{Haar}}(P_a))} = \max_{a} \left|\frac{\Tr(\Pi_a(\Phi_{\mathcal{E}})(\Pi_a))}{\Tr(\Pi_a \Phi_{\text{Haar}}(\Pi_a)) } - 1\right|
\end{equation}

We will provide a justification here. For the brickwork circuits we consider, there exists a moment channel $\Psi$ such that $\Phi = \Psi^*\Psi$ where $\Psi^*$ is the adjoint of $\Psi$ (i.e. for all operators $A, B$, $\Tr(A\;\Psi(B)) = \Tr(\Psi^*(A)\;B)$). The Haar measure is invariant under $U \mapsto U^{\dagger}$, therefore for odd and even layers we have $\Phi_{\text{odd}}^* = \Phi_{\text{odd}}$ and $\Phi_{\text{even}}^* = \Phi_{\text{even}}$. We can then verify that for $L$ even,
\begin{align}
    \Phi^{(L)} = \Phi^{(L/2)\:*} \Phi^{(L/2)}
\end{align}
and for $L$ odd
\begin{align}
    \Phi^{(L)} = (\Phi_{\text{even}}\Phi^{((L-1)/2)})^* (\Phi_{\text{even}}\Phi^{((L-1)/2)})
\end{align}
We verify these equalities by using the fact that $\Phi_{\text{odd}}$ and $\Phi_{\text{even}}$ are self-adjoint and idempotent. It is a similar calculation as in the proof of lemma \ref{lemma:design_error_chi_square}.

We then have $(\Psi - \Phi_{\text{Haar}})^*(\Psi - \Phi_{\text{Haar}}) = \Psi^*\Psi - \Phi_{\text{Haar}} = \Phi_{\mathcal{E}} - \Phi_{\text{Haar}}$.

We then apply the Cauchy-Schwarz inequality

\begin{align}
    \Tr(P_b(\Phi_{\mathcal{E}} - \Phi_{\text{Haar}})(P_a))^2 &= \Tr((\Psi - \Phi_{\text{Haar}})(P_b)(\Psi - \Phi_{\text{Haar}})(P_a))^2\\
    &\leq \Tr([(\Psi - \Phi_{\text{Haar}})(P_b)]^2)\:\Tr([(\Psi - \Phi_{\text{Haar}})(P_a)]^2)\\
    &= |\Tr(P_b(\Psi - \Phi_{\text{Haar}})^*(\Psi - \Phi_{\text{Haar}})(P_b)) |\:\:|\Tr(P_a(\Psi - \Phi_{\text{Haar}})^*(\Psi - \Phi_{\text{Haar}})(P_a))|\\
    &= |\Tr(P_b(\Phi_{\mathcal{E}} - \Phi_{\text{Haar}})(P_b))|\:\:|\Tr(P_a(\Phi_{\mathcal{E}} - \Phi_{\text{Haar}})(P_a))|
\end{align}

Furthermore, $\Tr(\Pi_b \:\Phi_{\text{Haar}}(\Pi_a))$ is constant in a given parity sector of $a$, and $\Tr(P_b \:\Phi_{\text{Haar}}(P_a)) = 0$ if $a$ and $b$ have different parity (see eqn \eqref{eqn:haar_projection} for details). So we have, for $a$ and $b$ of the same parity, 

\begin{align}
    \Tr(P_b \:\Phi_{\text{Haar}}(P_a))^2 &= \Tr(P_a)^2\Tr(P_b)^2 \Tr(\Pi_b \:\Phi_{\text{Haar}}(\Pi_a))^2\\
    &= \Tr(P_a)^2\Tr(P_b)^2 \:\Tr(\Pi_a \:\Phi_{\text{Haar}}(\Pi_a))\:\Tr(\Pi_b \:\Phi_{\text{Haar}}(\Pi_b))\\
    &= \Tr(P_a \:\Phi_{\text{Haar}}(P_a))\:\Tr(P_b \:\Phi_{\text{Haar}}(P_b))
\end{align}

Therefore

\begin{equation}
 \max_{a, b} \frac{|\Tr(P_b\:(\Phi_{\mathcal{E}} - \Phi_{\text{Haar}})(P_a))|}{\Tr(P_b\: \Phi_{\text{Haar}}(P_a))} \leq \max_{a} \frac{|\Tr(P_a\:(\Phi_{\mathcal{E}} - \Phi_{\text{Haar}})(P_a))|}{\Tr(P_a\: \Phi_{\text{Haar}}(P_a))}
\end{equation}

\subsection{Transformation to a Markov process}
\label{app:elementary_markov_process}

In this subsection, we will show that the second moment operator of a Haar random 2 qudits gates $\Phi$ applied to $\Pi_a$ can be mapped to a Markov process on the space of $\{\Pi_a\}$.

Let us consider the operators $\Pi_a$ restricted to the sites where $\Phi$ is applied. We then have only 4 elements, that we will note $\Pi_{00}, \: \Pi_{01}, \:\Pi_{10}, \:\Pi_{11}$.

$\Phi$ is  a Markov process on the basis elements $\Pi_{00}, \Pi_{10}, \Pi_{01}, \Pi_{11}$, described by the matrix

\begin{equation}
    \Gamma = \begin{pmatrix}
    \alpha & 0 & 0 & \alpha \\
    0 & 1/2 & 1/2 & 0 \\
    0 & 1/2 & 1/2 & 0 \\
    \beta & 0 & 0 & \beta
    \end{pmatrix}, \quad \text{with } \alpha = \frac{(q+1)^2}{2(q^2+1)} \text{ and }\beta = \frac{(q-1)^2}{2(q^2+1)}.
\end{equation}
$\Gamma$ is column stochastic.

In the local basis $\{\I\I, \:\I F,\: F\I,\: FF\}$, the operator $\Phi$ is given  by \cite{Deneris2025}:
\begin{align}
    \Phi(\I\I) &= \I\I\\
    \Phi(FF) &= FF\\
    \Phi(\I F) &= \Phi(F\I) = \gamma(\I\I + FF), \quad \quad \gamma = \frac{q}{q^2+1}
\end{align}

Now if we write everything in the $P_a$ basis, we have
\begin{align}
    \Phi(P_{a_1a_2}) &= \Phi((\I +(-1)^{a_1} F)(\I+(-1)^{a_2}F)) = \I\I + (-1)^{a_1+a_2}FF + \gamma ( (-1)^{a_1}+(-1)^{a_2})(\I\I+FF) 
\end{align}

We will show that $\Phi$ conserves the parity $a_1 \oplus a_2$ by its action.

Indeed, if $a_1\oplus a_2=0$, we have $a_1 = a_2 =0 \text{ or } 1$. Therefore
\begin{align}
    \Phi(P_{a_1a_2}) &= \Phi((\I +(-1)^{a_1} F)(\I+(-1)^{a_2}F)) = \I\I + FF + 2\gamma (-1)^{a_1}(\I\I+FF)\\
    &= (1+2\gamma (-1)^{a_1})(\I\I+FF) = (1+2\gamma (-1)^{a_1})\frac{1}{2}((\I+F)(\I+F) + (\I-F)(\I-F))\\
    &= \frac{1+2\gamma (-1)^{a_1}}{2}(P_{00} + P_{11})
\end{align}

On the contrary, if $a_1\oplus a_2=1$, we have $a_1 = 1-a_2$ and $(-1)^{a_1} + (-1)^{a_2} = 0$ so we have
\begin{align}
    \Phi(P_{a_1a_2}) &= \I\I - FF = \frac{1}{2}((\I+F)(\I-F) + (\I-F)(\I+F)) = \frac{1}{2}(P_{01} + P_{10})
\end{align}

We now express everything in the normalized basis, and we have
\begin{align}
    \Tr(P_{00}) &= (q^2 + q)^2 = q^2(q+1)^2\\
    \Tr(P_{11}) &= (q^2 - q)^2 = q^2(q-1)^2\\
    \Tr(P_{01}) &= \Tr(P_{10}) = (q^2+q)(q^2 - q) = q^2(q+1)(q-1)
\end{align}

The easiest case is $a_1+a_2 = 1$, then we have

\begin{align}
    \Phi(P_{01}) &= \Phi(P_{10}) = \frac{1}{2}(P_{01} + P_{10})\\
    \frac{\Phi(P_{01})}{\Tr(P_{01})} &= \frac{\Phi(P_{10})}{\Tr(P_{10})} = \frac{P_{01} + P_{10}}{2q^2(q+1)(q-1)}\\
    \Phi(\Pi_{01}) &= \Phi(\Pi_{10}) = \frac{1}{2}(\Pi_{01} + \Pi_{10})
\end{align}

If $a_1=a_2 = 0$, we have

\begin{align}
    \frac{\Phi(P_{00})}{\Tr(P_{00})} &= \frac{1+2\gamma}{2}\left(\frac{P_{00}}{\Tr(P_{00})} + \frac{\Tr(P_{11})}{\Tr(P_{00})}\frac{P_{11}}{\Tr(P_{11})}\right)\\
    &= \frac{(q+1)^2}{2(q^2+1)}\left(\frac{P_{00}}{\Tr(P_{00})} + \frac{(q-1)^2}{(q+1)^2}\frac{P_{11}}{\Tr(P_{11})}\right)\\
    &= \frac{(q+1)^2}{2(q^2+1)}\frac{P_{00}}{\Tr(P_{00})} + \frac{(q-1)^2}{2(q^2+1)}\frac{P_{11}}{\Tr(P_{11})}\\
    \Phi(\Pi_{00})&= \alpha \:\Pi_{00} + \beta \:\Pi_{11}
\end{align}

Similarly we have if $a_1 = a_2 = 1$,

\begin{align}
    \frac{\Phi(P_{11})}{\Tr(P_{11})} &= \frac{1-2\gamma}{2}\left(\frac{\Tr(P_{00})}{\Tr(P_{11})}\frac{P_{00}}{\Tr(P_{00})} + \frac{P_{11}}{\Tr(P_{11})}\right)\\
    &= \frac{(q-1)^2}{2(q^2+1)}\left(\frac{(q+1)^2}{(q-1)^2}\frac{P_{00}}{\Tr(P_{00})} + \frac{P_{11}}{\Tr(P_{11})}\right)\\
    &= \frac{(q+1)^2}{2(q^2+1)}\frac{P_{00}}{\Tr(P_{00})} + \frac{(q-1)^2}{2(q^2+1)}\frac{P_{11}}{\Tr(P_{11})}\\
    \Phi(\Pi_{11})&= \alpha \:\Pi_{00} + \beta \:\Pi_{11}
\end{align}
We get the same expression as $\Phi(\Pi_{00})$.

$\Phi$ is then a Markov process on the basis elements $\Pi_{00}, \Pi_{10}, \Pi_{01}, \Pi_{11}$, described by the matrix

\begin{equation}
    \Gamma = \begin{pmatrix}
    \alpha & 0 & 0 & \alpha \\
    0 & 1/2 & 1/2 & 0 \\
    0 & 1/2 & 1/2 & 0 \\
    \beta & 0 & 0 & \beta
    \end{pmatrix}, \quad \text{with } \alpha = \frac{(q+1)^2}{2(q^2+1)} \text{ and }\beta = \frac{(q-1)^2}{2(q^2+1)}.
\end{equation}

\section{Proof of lemmas}

\subsection{Proof of lemma 
\label{app:proof_invariant_distribution}
\ref{lemma:invariant_distribution}}

\invariantDistribution*

\begin{proof}

Let us express the moment channel as a function of the matrix $\Lambda^{(L)}$. We have

\begin{align}
    \Tr(\Pi_a \:\Phi^{(L)}(\Pi_a)) = \Tr\left(\Pi_a \:\sum_b \Lambda^{(L)}_{ba}\:\Pi_b\right) = \Lambda^{(L)}_{aa}\:\Tr(\Pi_a^2)=\Lambda^{(L)}_{aa}\:\frac{2^n}{\Tr(P_a)}
\end{align}
where we used the definition of $\Lambda$ and Eq.\eqref{eqn:prod_pi_ab}.

Now let us look at $\Phi_{\text{Haar}}(\Pi_a)$. We have, by the Schur-Weyl duality \cite{mele2024introduction},

\begin{align}
    \Phi_{\text{Haar}}(\Pi_a) &= \frac{\Tr(\Pi_a \: \I^{\otimes n}) - \Tr(\Pi_a \: F^{\otimes n})/q^n}{q^{2n}-1}\I^{\otimes n} + \frac{\Tr(\Pi_a \: F^{\otimes n}) - \Tr(\Pi_a \: \I^{\otimes n})/q^n}{q^{2n}-1}F^{\otimes n}\\
    \label{eqn:haar_projection}
    &= \frac{1 - (-1)^{|a|}/q^n}{q^{2n}-1}\I^{\otimes n} + \frac{(-1)^{|a|} -1/q^n}{q^{2n}-1}F^{\otimes n}\\
    &= \frac{1 - (-1)^{|a|}/q^n}{q^{2n}-1}(\I^{\otimes n} + (-1)^{|a|}F^{\otimes n})\\
    \label{eqn:haar_moment_projection}
    \Tr(\Pi_a \:\Phi_{\text{Haar}}(\Pi_a)) &= \frac{1 - (-1)^{|a|}/q^n}{q^{2n}-1}(\Tr(\Pi_a\:\I^{\otimes n}) + (-1)^{|a|}\Tr(\Pi_a\:F^{\otimes n})) \\
    &= \frac{1 - (-1)^{|a|}/q^n}{q^{2n}-1}(1 + (-1)^{2|a|}) = 2\frac{1 - (-1)^{|a|}/q^n}{q^{2n}-1} \\
    &= 2 \frac{q^n - (-1)^{|a|}}{q^n(q^n+(-1)^{|a|})(q^n-(-1)^{|a|})}\\
    &= \frac{2}{q^n(q^n+(-1)^{|a|})}
\end{align}

We also have,
\begin{align}
    \sum_{b, \:|b| \:\text{even}} \Tr(P_b) &= q^n\: \sum_{b, \:|b| \:\text{even}} (q+1)^{n - |b|} (q-1)^{|b|} = q^n\:\sum_{k=0, \:k \:\text{even}}^n\binom{n}{k} (q+1)^{n-k}(q-1)^k\\
    &= q^n \:\frac{(q+1+q-1)^n + (q+1- (q-1))^n}{2} = q^n \frac{(2q)^n+2^n}{2} = (2q)^n\:\frac{q^n+1}{2}\\
    \sum_{b, \:|b| \:\text{odd}} \Tr(P_b) &=q^n \:\frac{(q+1+q-1)^n - (q+1- (q-1))^n}{2} =  (2q)^n\:\frac{q^n-1}{2}
\end{align}
Therefore
\begin{align}
    \pi(a) &= \frac{2\:\Tr(P_a)}{(2q)^n\:(q^n+(-1)^{|a|})}= \frac{\Tr(P_a)}{2^n}\:\Tr(\Pi_a \:\Phi_{\text{Haar}}(\Pi_a))
\end{align}

and 

\begin{align}
    \frac{\Tr(\Pi_a \:\Phi^{(L)}(\Pi_a))}{\Tr(\Pi_a \:\Phi_{\text{Haar}}(\Pi_a))} &= \Lambda_{aa}^{(L)} \frac{2^n}{\Tr(P_a)} \frac{\Tr(P_a)}{2^n}\frac{1}{\pi(a)} = \frac{\Lambda^{(L)}_{aa}}{\pi(a)}
\end{align}

Furthermore, if we decompose $\Phi_{\text{Haar}}(\Pi_a)$ in the $\Pi_a$ basis, we have

\begin{align}
    \Phi_{\text{Haar}}(\Pi_a) &= \sum_x \Tr(\Pi_x \:\Phi_{\text{Haar}}(\Pi_a))\frac{\Pi_x}{\Tr(\Pi_x^2)}\\
    &= \sum_x \frac{\Tr(P_x)}{2^n}\Tr(\Pi_x \:\Phi_{\text{Haar}}(\Pi_a)) \:\:\Pi_x\\
    &= \sum_x \pi(x)\: \Pi_x
\end{align}

We used the fact that $\Tr(\Pi_x \:\Phi_{\text{Haar}}(\Pi_a))$ is independent of $x$ in the same parity sector as $a$ (cf Eq. \eqref{eqn:haar_moment_projection} for all $x$, $\Tr(\Pi_x) = 1$ and $ \Tr(\Pi_x \:F^{\otimes n}) = (-1)^{|x|} = (-1)^{|a|}$).\\

Finally, because $\Phi^{(L)}\Phi_{\text{Haar}} = \Phi_{\text{Haar}}$ we have that

\begin{equation}
    \Phi^{(L)}\:\Phi_{\text{Haar}}(\Pi_a) = \sum_x (\Lambda^{(L)}\pi)(x) \: \Pi_x = \sum_x \pi(x)\: \Pi_x
\end{equation}

Therefore $\Lambda^{(L)} \pi = \pi$ and $\pi$ is the stationary distribution.

\end{proof}

\subsection{Proof of lemma \ref{lemma:design_error_chi_square}}
\label{app:proof_design_error_chi_square}

\errorChiSquare*

\begin{proof}
    For a sequence of matrix multiplications $\Lambda =\Prod_{t=1}^q \Lambda^{(t)}$ where $\Lambda^{(t)} = \Lambda_{\text{odd}}$ or $\Lambda^{(t)} = \Lambda_{\text{even}}$, we note $\Lambda^{\text{rev}} = \Prod_{t=q}^1 \Lambda^{(t)}$.

We will show a pseudo detailed balance relationship
\begin{equation}
    \forall \:(u, v),\quad \pi(v)\; \Lambda_{uv} = \pi(u)\; \Lambda_{vu}^{\text{rev}}
\end{equation}   

We use the technical lemma \ref{lemma:detailed_balance_half_layer} that states that the transition matrices $\Lambda_{\text{odd}}$ and $\Lambda_{\text{even}}$ satisfy the detailed balance
    \begin{align}
        \forall (u,v), \quad\pi(v)\:(\Lambda_{\text{odd}})_{uv} = \pi(u)\:(\Lambda_{\text{odd}})_{vu} \quad \\
        \forall (u,v), \quad\pi(v)\:(\Lambda_{\text{even}})_{uv} = \pi(u)\:(\Lambda_{\text{even}})_{vu} \quad
    \end{align}
\\

We explicitly expand the coefficients of the matrix product and we apply the detailed balance relationship to each matrix $\Lambda^{(t)}$.
\begin{align}
    \pi(v)\; \Lambda_{uv} &= \pi(v)\:\sum_{k_1, k_2\dots k_{q-1}} (\Lambda^{(1)})_{u, k_1}\:(\Lambda^{(2)})_{k_1, k_2}\dots (\Lambda^{(q)})_{k_{q-1}, v}\\
    &=\pi(v)\:\sum_{k_1, k_2\dots k_{q-1}} \frac{\pi(u)}{\pi(k_1)}(\Lambda^{(1)})_{k_1, u}\:\frac{\pi(k_1)}{\pi(k_2)}(\Lambda^{(2)})_{k_2, k_1}\dots \frac{\pi(k_{q-1})}{\pi(v)}(\Lambda^{(q)})_{v,k_{q-1}}
\end{align}

We then simplify all the coefficients of $\pi(k_i)$, the only one that remains is $\pi(u)$, and we rearrange the terms. We finally identify the sum as a coefficient of the matrix $\Lambda^{\text{rev}}$.

\begin{align}
    \pi(v)\; \Lambda_{uv} &=\pi(u)\:\sum_{k_1, k_2\dots k_{q-1}} (\Lambda^{(1)})_{k_1, u}\:(\Lambda^{(2)})_{k_2, k_1}\dots (\Lambda^{(q)})_{v,k_{q-1}}\\
    &= \pi(u)\:\sum_{k_1, k_2\dots k_{q-1}} (\Lambda^{(q)})_{v,k_{q-1}}\dots (\Lambda^{(2)})_{k_2, k_1}\:(\Lambda^{(1)})_{k_1, u}\\
    &= \pi(u) \Lambda^{\text{rev}}_{vu}
\end{align}

Now let $\tilde \Lambda = \Lambda^{(L/2)}$ if $L$ is even, and $\tilde \Lambda = \Lambda_{\text{even}}\Lambda^{((L-1)/2)}$ if $L$ is odd. We then have 

\begin{equation}
    \Lambda^{(L)} = \tilde\Lambda^{\text{rev}}\:\tilde\Lambda
\end{equation}

 We indeed have if $L$ is even, by using the fact that $\Lambda_{\text{odd}}^2=\Lambda_{\text{odd}}$ because the moment channel of a half layer is a projector,

\begin{align}
    \Lambda^{(L)} &= (\Lambda_{\text{odd}}\Lambda_{\text{even}})^{L}\Lambda_{\text{odd}} =(\Lambda_{\text{odd}}\Lambda_{\text{even}})^{L/2}(\Lambda_{\text{odd}}\Lambda_{\text{even}})^{L/2}\Lambda_{\text{odd}} \\
    &= (\Lambda_{\text{odd}}\Lambda_{\text{even}})^{L/2}\Lambda_{\text{odd}}(\Lambda_{\text{odd}}\Lambda_{\text{even}})^{L/2}\Lambda_{\text{odd}}\\
    &= \Lambda_{\text{odd}}(\Lambda_{\text{even}}\Lambda_{\text{odd}})^{L/2}(\Lambda_{\text{odd}}\Lambda_{\text{even}})^{L/2}\Lambda_{\text{odd}}\\ &=\tilde\Lambda^{\text{rev}}\:\tilde\Lambda
\end{align}

If $L$ is odd, we similarly use the fact that $\Lambda_{\text{even}}^2=\Lambda_{\text{even}}$ and we have

\begin{align}
    \Lambda^{(L)} &= (\Lambda_{\text{odd}}\Lambda_{\text{even}})^{L}\Lambda_{\text{odd}} =(\Lambda_{\text{odd}}\Lambda_{\text{even}})^{(L-1)/2}\Lambda_{\text{odd}}\Lambda_{\text{even}}(\Lambda_{\text{odd}}\Lambda_{\text{even}})^{(L-1)/2}\Lambda_{\text{odd}} \\
    &= (\Lambda_{\text{odd}}\Lambda_{\text{even}})^{(L-1)/2}\Lambda_{\text{odd}}\Lambda_{\text{even}}^2(\Lambda_{\text{odd}}\Lambda_{\text{even}})^{(L-1)/2}\Lambda_{\text{odd}}\\
    &= \Lambda_{\text{odd}}(\Lambda_{\text{even}}\Lambda_{\text{odd}})^{(L-1)/2}\Lambda_{\text{even}}^2(\Lambda_{\text{odd}}\Lambda_{\text{even}})^{(L-1)/2}\Lambda_{\text{odd}}\\
    &=\tilde\Lambda^{\text{rev}}\:\tilde\Lambda
\end{align}

We then have

\begin{align}
    \frac{\Lambda^{(L)}_{a, a}}{\pi(a)}-1 &= \frac{1}{\pi(a)}\sum_x (\tilde\Lambda^{\text{rev}})_{ax}\:(\tilde\Lambda)_{xa}-1\\
    &= \frac{1}{\pi(a)} \sum_x \frac{\pi(a)}{\pi(x)}(\tilde\Lambda)_{xa}(\tilde\Lambda)_{xa} - 1\\
    &= \sum_x \frac{(\tilde\Lambda_{xa})^2}{\pi(x)} - 1\\
&=\sum_x\frac{\left(\tilde\Lambda_{xa}-\pi(x)\right)^2}{\pi(x)}
\end{align}

\end{proof}

\begin{lemma}
\label{lemma:detailed_balance_half_layer}
    The half layer transition matrices $\Lambda_{\text{odd}}$ and $\Lambda_{\text{even}}$ satisfy the detailed balance
    \begin{equation}
        \forall (u,v), \quad\pi(v)\:\Lambda_{uv} = \pi(u)\:\Lambda_{vu} \quad 
    \end{equation}
    where $\Lambda$ denotes either $\Lambda_{\text{odd}}$ or $\Lambda_{\text{even}}$.
\end{lemma}
\begin{proof}

We will show first that the 2 sites channel represented by the matrix $\Gamma$ in the $\Pi_a$ basis satisfies the detailed balance
    \begin{equation}
        \pi(v)\:\Gamma_{uv} = \pi(u)\:\Gamma_{vu}
    \end{equation}

Let us consider $\Phi$ applied to sites $i$ and $j$. Let us note $B$ the remainder of indices, such that $a = (b, \:a_i,\: a_j)$.
    
    $\Tr(P_a)$ can be factorized over all the sites, and the global parity does not change, so we have
    \begin{align}
        \pi(b, 00) &= \frac{2\:\Tr(P_b)\:\Tr(P_{00})}{(2q)^n\:(q^n+(-1)^{|a|})} = \frac{2\:\Tr(P_b)}{(2q)^n\:(q^n+(-1)^{|a|})}\: q^2(q+1)^2 = \mu (q+1)^2 \\
        \pi(b, 11) &= \frac{2\:\Tr(P_b)\:\Tr(P_{11})}{(2q)^n\:(q^n+(-1)^{|a|})} = \frac{2\:\Tr(P_b)}{(2q)^n\:(q^n+(-1)^{|a|})}\: q^2(q-1)^2 = \mu (q-1)^2\\
        \pi(b, 01) &= \frac{2\:\Tr(P_b)\:\Tr(P_{01})}{(2q)^n\:(q^n+(-1)^{|a|})} = \frac{2\:\Tr(P_b)}{(2q)^n\:(q^n+(-1)^{|a|})}\: q^2(q+1)(q-1) = \nu (q^2-1) \\
        \pi(b, 10) &= \frac{2\:\Tr(P_b)\:\Tr(P_{10})}{(2q)^n\:(q^n+(-1)^{|a|})} = \frac{2\:\Tr(P_b)}{(2q)^n\:(q^n+(-1)^{|a|})}\: q^2(q+1)(q-1) = \nu (q^2-1) \\
    \end{align}
    where we introduced constants $\mu$ and $\nu$ that only depend on $b$.

    We will show that $\pi$ satisfies the detailed balance. Because the only transitions allowed are the ones that conserve parity, we have that
    \begin{align}
        \pi(b, 11)\: \Gamma_{00, 11} &= \mu (q-1)^2 \alpha  = \mu (q+1)^2 \frac{(q-1)^2}{(q+1)^2}\alpha= \mu (q+1)^2\:\beta = \pi(b, 00) \:\Gamma_{11, 00}\\
        \pi(b, 10)\: \Gamma_{01, 10} &= \nu (q^2-1)\frac{1}{2} = \pi(b, 01)\: \Gamma_{10, 01}
    \end{align}

Let us note $\Gamma^{(i, j)}$ the transition matrix associated to the second moment channel of a Haar random 2 qudits gate applied to the sites $(i, j)$. All matrices that compose a half layer satisfy the detailed balance. Furthermore, they all commute within a half layer. So a coefficient $\Lambda_{uv}$ can be expressed as
    \begin{align}
    \Lambda_{uv} &= \left(\prod_{i=1}^{n/2} \Gamma^{(2i-1, \:2i)}\right)_{uv}= \sum_{w_1, \dots w_{n/2-1}}\Gamma^{(1, 2)}_{u, w_1}\:\Gamma^{(3, 4)}_{w_1, w_2}\dots \Gamma^{(n-1, n)}_{w_{n/2-1},v}\\
\end{align}
We apply the detailed balance individually to each term and all the evaluations of $\pi$ to intermediate indices cancel out
\begin{align}
    \Lambda_{uv} &= \sum_{w_1, \dots w_{n/2-1}}\Gamma^{(1, 2)}_{u, w_1}\:\Gamma^{(3, 4)}_{w_1, w_2}\dots \Gamma^{(n-1, n)}_{w_{n/2-1},v}\\
    &= \sum_{w_1, \dots w_{n/2-1}}\frac{\pi(u)}{\pi(w_1)}\Gamma^{(1, 2)}_{w_1, u}\:\frac{\pi(w_1)}{\pi(w_2)}\Gamma^{(3, 4)}_{w_2, w_1}\:\dots\: \frac{\pi(w_{n/2-1})}{\pi(v)}\Gamma^{(n-1, n)}_{v, w_{n/2-1}}\\
    &= \frac{\pi(u)}{\pi(v)}\sum_{w_1, \dots w_{n/2-1}}\Gamma^{(1, 2)}_{w_1, u}\:\Gamma^{(3, 4)}_{w_2, w_1}\:\dots\: \Gamma^{(n-1, n)}_{v, w_{n/2-1}}
\end{align}

We identify the term as a coefficient of a matrix product, and we use the fact that all the matrices commute so we can rearrange the terms

\begin{align}
    \Lambda_{uv} &= \frac{\pi(u)}{\pi(v)}\sum_{w_1, \dots w_{n/2-1}}\Gamma^{(1, 2)}_{w_1, u}\:\Gamma^{(3, 4)}_{w_2, w_1}\:\dots\: \Gamma^{(n-1, n)}_{v, w_{n/2-1}}\\
    &= \frac{\pi(u)}{\pi(v)}\:\left(\prod_{i=n/2}^{1} \Gamma^{(2i-1, \:2i)}\right)_{vu} = \frac{\pi(u)}{\pi(v)}\:\left(\prod_{i=1}^{n/2} \Gamma^{(2i-1, \:2i)}\right)_{vu}\\
    &= \frac{\pi(u)}{\pi(v)}\:\Lambda_{vu}
\end{align}

\end{proof}

\subsection{Moment channel in the cumulative parities basis and link to Glauber dynamics}
\label{app:decomposition_lambda}

We can rewrite the matrix $\widehat{\Lambda}_{i,i+1}$ as a sum of 3 matrices

\begin{align}
\widehat{\Lambda}_{i,i+1}
=
\,
\;
\begin{pmatrix}
\alpha & \alpha & 0 & 0 & 0 & 0 & 0 & 0\\
\beta & \beta & 0 & 0 & 0 & 0 & 0 & 0\\[3pt]
0 & 0 & 1/2 & 1/2 & 0 & 0 & 0 & 0\\
0 & 0 & 1/2 & 1/2 & 0 & 0 & 0 & 0\\[3pt]
0 & 0 & 0 & 0 & 1/2 & 1/2 & 0 & 0\\
0 & 0 & 0 & 0 & 1/2 & 1/2 & 0 & 0\\[3pt]
0 & 0 & 0 & 0 & 0 & 0 & \beta & \beta\\
0 & 0 & 0 & 0 & 0 & 0 & \alpha & \alpha
\end{pmatrix}.
\end{align}

\begin{align}
\label{eqn:lambda_mixture}
\widehat{\Lambda}_{i,i+1}
&=
(1-r)\begin{pmatrix}
1/2 & 1/2 & 0 & 0 & 0 & 0 & 0 & 0\\
1/2 & 1/2 & 0 & 0 & 0 & 0 & 0 & 0\\[3pt]
0 & 0 & 1/2 & 1/2 & 0 & 0 & 0 & 0\\
0 & 0 & 1/2 & 1/2 & 0 & 0 & 0 & 0\\[3pt]
0 & 0 & 0 & 0 & 1/2 & 1/2 & 0 & 0\\
0 & 0 & 0 & 0 & 1/2 & 1/2 & 0 & 0\\[3pt]
0 & 0 & 0 & 0 & 0 & 0 & 1/2 & 1/2\\
0 & 0 & 0 & 0 & 0 & 0 & 1/2 & 1/2
\end{pmatrix}+\frac{r}{2}\begin{pmatrix}
1 & 1 & 0 & 0 & 0 & 0 & 0 & 0\\
0 & 0 & 0 & 0 & 0 & 0 & 0 & 0\\[3pt]
0 & 0 & 0 & 0 & 0 & 0 & 0 & 0\\
0 & 0 & 1 & 1 & 0 & 0 & 0 & 0\\[3pt]
0 & 0 & 0 & 0 & 1 & 1 & 0 & 0\\
0 & 0 & 0 & 0 & 0 & 0 & 0 & 0\\[3pt]
0 & 0 & 0 & 0 & 0 & 0 & 0 & 0\\
0 & 0 & 0 & 0 & 0 & 0 & 1 & 1
\end{pmatrix}+\frac{r}{2}\begin{pmatrix}
1 & 1 & 0 & 0 & 0 & 0 & 0 & 0\\
0 & 0 & 0 & 0 & 0 & 0 & 0 & 0\\[3pt]
0 & 0 & 1 & 1 & 0 & 0 & 0 & 0\\
0 & 0 & 0 & 0 & 0 & 0 & 0 & 0\\[3pt]
0 & 0 & 0 & 0 & 0 & 0 & 0 & 0\\
0 & 0 & 0 & 0 & 1 & 1 & 0 & 0\\[3pt]
0 & 0 & 0 & 0 & 0 & 0 & 0 & 0\\
0 & 0 & 0 & 0 & 0 & 0 & 1 & 1
\end{pmatrix}.\\
&= (1-r)\hat \Lambda^{\text{random}} + \frac{r}{2}\hat \Lambda^{+} + \frac{r}{2}\hat \Lambda^{-}
\end{align}

$\hat\Lambda^{\text{random}}$ corresponds to an update probability where the new value of $y_i$ is chosen at random independently of the values of $y_{i-1}$ and $y_{i+1}$, $\hat\Lambda^{+}$ corresponds to the action of copying $y_{i+1}$ and $\hat\Lambda^{-}$ corresponds to the action of copying $y_{i-1}$.

Let $y_i'$ be the new value of $y_i$. We can write the probabilities of $y_i'$ as

\begin{align}
    \PP(y_i'=1) &= \frac{1-r}{2} + \frac{r}{2}(y_{i-1} + y_{i+1})\\
    \PP(y_i'=0) &= \frac{1-r}{2} + \frac{r}{2}((1-y_{i-1}) + (1-y_{i+1}))
\end{align}

We now detail how it is the same as the Glauber dynamics for Ising models \cite{glauber1963time}.
Glauber considers a spin chain of $n$ sites, represented by a vector $\boldsymbol{\sigma} \in \{-1, 1\}^n$, that evolve at each step given a probability law. The probability of a site $\sigma_i$ to be flipped is equal to

\begin{align}
    w(\sigma_i) = \frac{1}{2}\left(1 - \frac{\gamma}{2}\sigma_i\:(\sigma_{i-1}+\sigma_{i+1})\right)
\end{align}

We will show that it corresponds exactly to our dynamics if we take the change of variable $\sigma_i = (-1)^{y_i}$. We indeed have the following relationship

\begin{align}
    \sigma_i = (1 - 2y_i), \qquad y_i = \frac{1-\sigma_i}{2}, \qquad 1- y_i = \frac{1+\sigma_i}{2}
\end{align}

If \(y_i=0\), the spin must flip to obtain \(y_i'=1\). If \(y_i=1\), the spin must remain unchanged. Therefore,

\begin{align}
\mathbb P(y_i'=1)
&=(1-y_i)w(\sigma_i)
+y_i(1-w(\sigma_i))=y_i+(1-2y_i)w(\sigma_i)\\[4pt]
&=\frac{1-\sigma_i}{2}+\sigma_i w(\sigma_i)=\frac{1-\sigma_i}{2}
+\frac{\sigma_i}{2}\left[
1-\frac{\gamma}{2}\sigma_i
(\sigma_{i-1}+\sigma_{i+1})
\right]\\[4pt]
&=\frac{1-\sigma_i}{2}
+\frac{\sigma_i}{2}
-\frac{\gamma}{4}\sigma_i^2
(\sigma_{i-1}+\sigma_{i+1})=\frac12-\frac{\gamma}{4}
(\sigma_{i-1}+\sigma_{i+1})\\[4pt]
&=\frac12-\frac{\gamma}{4}
\left[(1-2y_{i-1})+(1-2y_{i+1})\right]\\[4pt]
&=\frac12-\frac{\gamma}{2}
+\frac{\gamma}{2}(y_{i-1}+y_{i+1}),
\end{align}

where we used \(\sigma_i^2=1\).

Similarly, if \(y_i=1\), the spin must flip to obtain \(y_i'=0\). If \(y_i=0\), the spin must remain unchanged.

\begin{align}
\mathbb P(y_i'=0)
&=w(\sigma_i)\:y_i
+(1-y_i)(1-w(\sigma_i))=1-y_i-(1-2y_i)w(\sigma_i)\\[4pt]
&=\frac{1+\sigma_i}{2}-\sigma_i w(\sigma_i)=\frac{1+\sigma_i}{2}
-\frac{\sigma_i}{2}\left[
1-\frac{\gamma}{2}\sigma_i
(\sigma_{i-1}+\sigma_{i+1})
\right]\\[4pt]
&=\frac{1+\sigma_i}{2}
-\frac{\sigma_i}{2}
+\frac{\gamma}{4}\sigma_i^2
(\sigma_{i-1}+\sigma_{i+1})=\frac12+\frac{\gamma}{4}
(\sigma_{i-1}+\sigma_{i+1})\\[4pt]
&=\frac12+\frac{\gamma}{4}
\left[(1-2y_{i-1})+(1-2y_{i+1})\right]\\[4pt]
&=\frac12-\frac{\gamma}{2} + \frac{\gamma}{4}
\left[(2-2y_{i-1})+(2-2y_{i+1})\right]\\
&= \frac{1-\gamma}{2} + \frac{\gamma}{2}\left[(1-y_{i-1}) + (1-y_{i+1})\right]
\end{align}

\subsection{Proof of lemma \ref{lemma:chi_square_bound_ancestors}}
\label{app:chi_square_bound_ancestors}

\chiSquareBoundAncestors*

\begin{proof}
For a graph $G$, the set of ancestors  $A_G$ is the set of indices whose value will be copied from the beginning to the end of the process. The output probability distribution $\hat\Lambda^{(L)}_G\:e_{y^{(a)}}$ only depends on $y^{(a)}$ through the values of $y^{(a)}$ on the set of ancestors $A_G$.
    For a bitstring $y$ we will note $z$ the substring on the set $A_G$ and $z'$ the substring on the complement, such that $y = (z, z')$ and we similarly write $y^{(a)} = (z^{(a)}, z'^{(a)})$. We exclude $y_n$ from $z'$ because it is the parity sector of $a$ that we assume constant during the dynamics. 

We define the reduction kernel $R_G$ acting on a probability distribution $p(y)$ as 

\begin{align}
    (R_G \:p)((z, 0)) &= \sum_{(z_1,\: z_1')} p((z_1,\: z_1'))\mathbbm 1\{z_1=z\}\\
    (R_G \:p)((z, z')) &= 0 \text{ if } z'\neq 0
\end{align}
Because we have excluded $y_n$, we do not map a global parity 1 to 0.

It is the marginal of the $A_G$ variables, extended over the whole space by applying a $0$ padding.
We also note $\hat\pi_{A_G}$ the marginal of $\hat\pi$ over the indices $A_G$, and we note
\begin{equation}
    \hat\pi_{A_G}(z^{(a)}) = (R_G \:\hat\pi)((z^{(a)}, 0))
\end{equation}

We then have 
\begin{align}
    \hat\Lambda_G^{(L)} = \hat\Lambda_G^{(L)}R_G
\end{align}

 Because the output distribution  $\hat\Lambda_G^{(L)} \:e_{y^{(a)}}$ only depends on the input values $z^{(a)}$, we have that
    \begin{align}
        \hat\Lambda_G^{(L)} \:e_{y^{(a)}} &= \hat\Lambda_G^{(L)} R_G\:e_{y^{(a)}}\\
         \hat\Lambda^{(L)}_G \hat\pi &= \hat\Lambda^{(L)}_G R_G\:\hat\pi
    \end{align}

    We then use the data processing inequality on the chi-square divergence to upper bound the divergence of the outputs by the divergence of the inputs

\begin{align}
    \chi^2\left(\hat\Lambda^{(L/2)}_G e_{y^{(a)}}\Big|\Big| \hat\Lambda^{(L/2)}_G\hat\pi\right)
    &= \chi^2\left(\hat\Lambda^{(L/2)}_G R_G\;e_{y^{(a)}}\Big|\Big| \hat\Lambda^{(L/2)}_GR_G\;\hat\pi\right)\\
    &\leq \chi^2\left( R_G\;e_{y^{(a)}}\Big|\Big| R_G\;\hat\pi\right)
\end{align}

We then compute explicitly the chi square divergence on the inputs, by isolating $y^{(a)}$ using the fact that $R_G\;e_{y^{(a)}}((z^{(a)}, 0))=1$ and $R_G\;e_{y^{(a)}}((z, z'))=0$ otherwise, and we simplify $(R_G\;\hat\pi)((z^{(a)}, 0)) = \hat\pi_{A_G}(z^{(a)})$.

\begin{align}
    \chi^2\left( R_G\;e_{y^{(a)}}\Big|\Big| R_G\;\hat\pi\right) &= \frac{\left(1-(R_G\;\hat\pi)((z^{(a)}, 0))\right)^2}{(R_G\;\hat\pi)((z^{(a)}, 0))}+\sum_{y^{(x)}\neq (z^{(a)}, 0)} \frac{(R_G\;\hat\pi)(y^{(x)})^2}{(R_G\;\hat\pi)(y^{(x)})}\\
    &= \frac{1}{\hat\pi_{A_G}(z^{(a)})} - 2  + (R_G\;\hat\pi)((z^{(a)}, 0)) + \sum_{y^{(x)}\neq (z^{(a)}, 0)} (R_G\;\hat\pi)(y^{(x)})\\
    &= \frac{1}{\hat\pi_{A_G}(z^{(a)})} - 2 + 1\\
    &= \frac{1}{\hat\pi_{A_G}(z^{(a)})} - 1
\end{align}

\end{proof}

\subsection{Proof of lemma \ref{lemma:bound_marginal_ancestors}}
\label{app:proof_bound_marginal_ancestors}

\boundMarginalAncestors*

\begin{proof}
    Let $y$ be a bitstring and $y^{(i)}$ equal to the bitstring where the index $i$ is flipped, we will note also $a^{(i)}$ the bitstring corresponding to $y^{(i)}$. If the $i$ bit of $y$ is flipped, it implies that both bits $i$ and $i+1$ of $a$ are flipped, and the parity $a_i\oplus a_{i+1}$ does not change. In particular, $(-1)^{|a|} = (-1)^{|a^{(i)}|}$.
So we have

\begin{align}
    \frac{\hat{\pi}(y^{(i)})}{\hat{\pi}(y)} = \frac{\pi(a^{(i)})}{\pi(a)} = \frac{\Tr(P_{a^{(i)}})}{\Tr(P_a)}=\frac{(q+1)^{n-|a^{(i)}|}(q-1)^{|a^{(i)}|}}{(q+1)^{n-|a|}(q-1)^{|a|}}
\end{align}
When only $y_i$ is flipped, at most 2 bits of $a$ can be flipped, so $\big||a^{(i)}| - |a|\big| \leq 2 $. This ratio is minimized in the case where $|a^{(i)}| = |a|+2$, so 

\begin{align}
  \frac{(q+1)^{n-|a^{(i)}|}(q-1)^{|a^{(i)}|}}{(q+1)^{n-|a|}(q-1)^{|a|}} \geq \frac{(q-1)^2}{(q+1)^2} = \frac{1}{c}
\end{align}

We can make the same reasoning for flipping $D$ indices among $A_G$, we note $y^D$ the bitstring we obtain. If we write $A_G$ as $\{i_1, \dots i_{|A_G|}\}$, we define $I_k = \{i_1, \dots i_k\}$ (with $I_{|A_G|} = A_G$) and we note $y^{I_k}$ the bitstring obtained when the bits at indices $I_k$ are flipped

and we have 

\begin{align}
    \frac{\hat{\pi}(y^{D})}{\hat{\pi}(y)} = \prod_{k=1}^{D} \frac{\hat{\pi}(y^{I_k})}{\hat{\pi}(y^{I_{k-1}})} \geq \frac{1}{c^{D}}
\end{align}

We can extend the same reasoning to $\hat \pi_{A_G}$ because

\begin{align}
    \hat \pi_{A_G}(z^{D}) = \sum_{z' \in \{0, 1\}^{n-|A_G|}}\hat\pi(z^{D}, z') \geq \frac{1}{c^{|D|}}\sum_{z' \in \{0, 1\}^{n-|A_G|}}\hat\pi(z, z')\:  = \frac{1}{c^{|D|}} \:\hat\pi_{A_G}(z)
\end{align}

Now let us fix a bitstring $z$, we can group all other bitstrings $w$ by their Hamming distance to $z$ (noted $d(w, z)$), and we have

\begin{align}
    1 &= \sum_{w\in \{0, 1\}^{|A_G|}} \hat \pi_{A_G}(w)\\
    &\leq \sum_{w\in \{0, 1\}^{|A_G|}} c^{d(w, z)}\:\hat \pi_{A_G}(z)\\
    &= \sum_{k=0}^{|A_G|} \binom{|A_G|}{k}\:c^{k}\: \hat \pi_{A_G}(z)= (1+c)^{|A_G|}\: \hat \pi_{A_G}(z)
\end{align}

So 
\begin{align}
    \hat\pi_{A_G}(z)^{-1} &\leq (1+c)^{|A_G|}
\end{align}
\end{proof}

\subsection{Proof of lemma \ref{lemma:bound_ancestors_count}}
\label{app:proof_bound_ancestors_count}

\boundAncestorsCount*

We first expand $(1+c)^{|A_G|}$ as a binomial sum, and we use the linearity of expectation
    \begin{align}
    \EE_G[(1+c)^{|A_G|}] &= \EE_G[(1+c)^{|A_G|}] = \EE\left[\sum_{k=0}^{|A_G|} \binom{|A_G|}{k}c^k\right]\\
    &=\EE\left[\sum_{k=0}^{n} \binom{|A_G|}{k}c^k\right] =\sum_{k=0}^{n} \EE_G\left[ \binom{|A_G|}{k}\right]c^k
\end{align}
where we used the convention $\displaystyle\binom{p}{k}=0$ if $k>p$.
 We then express $\EE_G\left[ \displaystyle\binom{|A_G|}{k}\right]$ as a sum over all subsets of indices of size $k$ of the probability that all elements of this subset become ancestors. 

 \begin{align}
    \EE_G\left[ \binom{|A_G|}{k}\right]&= \EE_G\left[\sum_{S \subset A_G,\: |S|=k} 1\right] \\
    &= \EE_G\left[\sum_{S \subset [n],\: |S|=k} \mathbbm{1}(S \subset A_G) \right]\\
    &= \EE_G\left[\sum_{S \subset [n],\: |S|=k} \mathbbm{1}(\text{all elements of }S \text{ are ancestors}) \right]\\
    &=\sum_{S \subset [n],\: |S|=k} \PP_G(\text{all elements of }S \text{ are ancestors})\\
\end{align}

We will now show that for a set $S$ of size $k$, the probability that all sites of $S$ become ancestors after $L$ layers is upper bounded by $r^{kL}$. We will prove this by induction, let $A_L$ be the set of ancestors after $L$ layers. Our induction hypothesis is that for all sets $S$ of size $k$, we have $\PP(S \subset A_L) \leq r^{kL}$. The statement is true for $L=0$.\\

Assume that the statement is true for general $L$, and let us prove it for $L+1$. Let $S$ be a set of indices of size $k$, we will decompose the copying decisions of $L+1$ layers by the copying decisions of the first layers, and the $L$ remaining ones. If all sites $S$ are copied at the first layer, there exists an injective map $f$ such that $f(i)$ represents the site in which $i$ has been copied, and let $f(S)$ denote the set of indices in which all elements of $S$ have been copied.

We say that $f$ is chosen if the corresponding copying operations occur in $G$. By injectivity of $f$ and independence of the copying decisions,

\begin{align}
\PP_G(f\text{ is chosen})=\left(\frac r2\right)^k.
\end{align}

Although one graph may contain several maps at the same time, it suffices that one of them satisfies $f(S)\subset A_L$ for all elements of $S$ to be ancestors after $L+1$ copying steps.

We then apply a union bound over all possible $f$, we use the independence between the layers to factorize the probabilities, and we use the induction assumption to bound $\PP(f(S) \subset A_L)$
\begin{align}
    \PP(S\subset A_{L+1}) &= \PP\left(
\bigcup_f
\{f\text{ is chosen}\}\cap\{f(S)\subseteq A_L\}
\right)\\
&\leq \sum_f \PP\left(
\{f\text{ is chosen}\}\cap\{f(S)\subseteq A_L\}
\right)\\
    &\leq \sum_f \PP(\{f\text{ is chosen}\})\: \PP(f(S) \subset A_L)\\
    & \leq \sum_f \left(\frac{r}{2}\right)^k r^{kL}
\end{align}

Since each index in $S$ has at most 2 neighbors, there are at most $2^k$ maps $f$ and

\begin{align}
    \PP(S\subset A_{L+1}) &\leq \sum_f \left(\frac{r}{2}\right)^k r^{kL}\\
    &\leq 2^k\left(\frac{r}{2}\right)^k r^{kL}\\
    &= r^{k(L+1)}
\end{align}

Furthermore, we can restrict ourselves to choose the ancestors among half of the original sites (the ones with even indices). Indeed, they are the only ones that can be carried through the end of the process. To understand why, let us look at what happens at the first layer. The values of $y_i$ with $i$ odd get updated, and they can choose to copy their neighbors which correspond to $y_i$ with $i$ even. Then, at the second layer, the values of $y_i$ with $i$ even will get updated, and the copies will be chosen from $y_i$ with $i$ odd. But $y_i$ with $i$ odd can only contain the values of $y_i$ with $i$ even at the beginning if they are not a random bit. That is why only the values of $y_i$ with $i$ even can be propagated from the beginning to the end.

\begin{align}
    \EE_G\left[ \binom{|A_G|}{k}\right]&= \sum_{S \subset [n],\: |S|=k} \PP_G(\text{all elements of }S \text{ are ancestors})\\
    &\leq\sum_{S \subset [n],\: |S|=k} r^{kL}\:\mathbbm{1}(\text{all elements of }S\text{ are even})\\
    &= \binom{n/2}{k} r^{kL}
\end{align}

We then have 
\begin{align}
    \EE_G[(1+c)^{|A_G|}] &= \sum_{k=0}^{n/2} \EE_G\left[ \binom{|A_G|}{k}\right]c^k \\
    &\leq \sum_{k=0}^{n/2} \binom{n/2}{k}c^k\:r^{kL}\\
    &= \left(1 + c\;r^L\right)^{n/2}
\end{align}

\section{Comparison to other 2-design constructions}
\label{app:applications}

An application of our result is to construct approximate 2-designs with shorter depth. Exact 2-designs using Clifford operations without ancillas on $n$ qubits can be generated in depth $7n-4$ \cite{maslov2023cnot}.

\cite{schuster2025random} propose an $\varepsilon$-approximate 2-design by constructing two layers of $2$ designs in blocks of size $2\log_2(4n/\varepsilon)$, therefore the depth of the overall circuit would be $2\cdot(7\cdot 2\ln(4n/\varepsilon)/\ln(2)-4) = (28/\ln(2)) \cdot \ln(n/\varepsilon) + 48$, and $28/\ln(2) \approx 40$.

In our construction, we find $L$ to reach a design error $\varepsilon$, which gives us

\begin{align}
    (1 + c r^L)^{n/2} - 1 &\leq \varepsilon\\
    c r^L&\leq (1+\varepsilon)^{2/n} - 1
\end{align}

We use the inequality $e^x - 1 \geq x$ and the concavity of $\ln(1+x)$ on $[0, 1]$ to bound

\begin{align}
    (1+\varepsilon)^{2/n} - 1\geq \frac{2}{n}\ln(1+\varepsilon) \geq \frac{2}{n}\ln(2)\:\varepsilon
\end{align}

Therefore
\begin{align}
    c r^L \leq \frac{2}{n}\ln(2)\:\varepsilon\\
    \ln(c) + L \ln(r) \leq \ln(\varepsilon/n) + \ln(2\ln(2))\\
    L \geq \frac{\ln(n/\varepsilon)}{\ln(1/r)} + \frac{\ln(c/(2\ln(2)))}{\ln(1/r)}
\end{align}

We use then in total $2L + 1$ layers, and for each 2 qubit gates, we use 3 CNOT gates, following the construction of \cite{bravyi20226}.
So in total, we would have a depth of $6L + 3$, which is equal for $q=2$ to 

\begin{align}
   6\cdot \frac{\ln(n/\varepsilon)}{\ln(5/4)} + 6\cdot \frac{\ln(9/(2\ln(2)))}{\ln(5/4)} + 3 \approx 27\cdot \ln(n/\varepsilon)+54
\end{align}

These results are summarized in Table \ref{tab:design_depth}.

% In the preamble: \usepackage{booktabs}

\begin{table}[htbp]
\centering
\caption{Upper bound of CNOT depth required to achieve a $2$ design}
\label{tab:design_depth}
\begin{tabular}{@{}llc@{}}
\toprule
\textbf{Result} & \textbf{Type of design} & \textbf{Required depth} \\
\midrule
\shortstack[l]{\cite{maslov2023cnot}}
  & Exact & $7n-4$ \\[4pt]
\cite{schuster2025random}
  & $\varepsilon$-approximate
  & $\displaystyle \approx 40\ln\!\left(\frac{n}{\varepsilon}\right)+48$ \\[4pt]
This work
  & $\varepsilon$-approximate
  & $\displaystyle \approx 27\ln\!\left(\frac{n}{\varepsilon}\right)+54$ \\
\bottomrule
\end{tabular}

\smallskip
\begin{minipage}{0.95\linewidth}
\small
\end{minipage}
\end{table}

\section{On the need for relative-error unitary designs}
\label{sec:need-relative-error}

Our main theorem shows that standard brickwork circuits form relative-error $\varepsilon$-approximate unitary $2$-designs in depth $O(\log(n/\varepsilon))$. For qubit brickwork circuits, Laracuente~\cite[Corollary~3.1]{laracuente2025quantum} previously established an additive-error guarantee in depth
\begin{equation}
    O\!\left(5^{\log^* n}\log(n/\varepsilon)\right),
\end{equation}
where $\log^* n$ denotes the iterated logarithm. Beyond the improvement in depth, the relative-error guarantee extends the applicability of our result. In particular, it controls arbitrary experiments that apply the same sampled unitary twice, including sequential applications with intermediate quantum processing.

\begin{lemma}[Operational meaning of relative-error $2$-designs~{\cite[Lemma~6]{schuster2025random}}]
\label{lem:relative-two-uses}
Let $\mathcal{E}$ be a relative-error $\varepsilon$-approximate unitary $2$-design, with $0<\varepsilon<1$. Consider a quantum experiment making two forward applications of the same sampled unitary, with arbitrary auxiliary systems and intervening quantum instruments independent of the sampled unitary. For every outcome event $s$, its ensemble-averaged probability satisfies
\begin{equation}
    (1-\varepsilon)p_{\text{Haar}}(s) \leq p_{\mathcal{E}}(s) \leq (1+\varepsilon)p_{\text{Haar}}(s).
    \label{eq:relative-two-use-probabilities}
\end{equation}
\end{lemma}

Our main theorem therefore allows the Haar-random unitary in such an experiment to be replaced by a random brickwork circuit of depth $O(\log(n/\varepsilon))$.

It is natural to ask whether a small additive design error provides an analogous guarantee. The following counterexample shows that even an exponentially small additive error can coexist with a deterministic return after two applications: every sampled unitary satisfies $U^2=I$.

For our counterexample, we use the ensemble of random reflections studied by Matsumoto~\cite[Sec.~4.1]{matsumoto2013weingarten}.
For $n\geq2$ qubits, writing $d=2^n$, the ensemble $\mathcal{R}$ is defined by
\begin{equation}
    U=VZV^\dagger,
    \qquad Z=\operatorname{diag}(I_{d/2},-I_{d/2}),
    \qquad V\sim\text{Haar}.
    \label{eq:reflection-construction}
\end{equation}
Thus each sampled unitary is a reflection, obtained by conjugating a fixed diagonal gate by a Haar-random unitary.

\begin{proposition}[Additive design error of random reflections]
\label{prop:reflection-additive}
The ensemble $\mathcal{R}$ satisfies
\begin{equation}
    \left\|\Phi_{\mathcal{R}}-\Phi_{\text{Haar}}\right\|_\diamond
    \leq \frac{8}{(d+1)(d-3)}
    \leq \frac{26}{d^2}.
    \label{eq:reflection-additive-bound}
\end{equation}
Thus, $\mathcal{R}$ is an additive-error unitary $2$-design with error $O(4^{-n})$.
\end{proposition}

We prove Proposition~\ref{prop:reflection-additive} below. In order to highlight the limitations of the additive-error guarantee, we can design a simple experiment using two applications of $U$ that distinguishes the ensemble $\mathcal{R}$ from Haar measure:
\begin{enumerate}
    \item Prepare $|0^n\rangle$.
    \item Sample a unitary $U$ from the ensemble being tested.
    \item Apply the same sampled unitary twice.
    \item Measure in the computational basis and accept if the outcome is $0^n$.
\end{enumerate}
Its average acceptance probability is
\begin{equation}
    p_{\mathcal{E}} = \EE_{U\sim\mathcal{E}}\left|\langle0^n|U^2|0^n\rangle\right|^2.
    \label{eq:two-use-return}
\end{equation}
The following proposition gives the average acceptance probabilities for the ensemble $\mathcal{R}$ and Haar measure, together with bounds for relative-error approximate unitary $2$-designs.
\begin{proposition}[Separation by a return experiment]
\label{prop:reflection-return}
The experiment above has acceptance probabilities
\begin{equation}
    p_{\mathcal{R}}=1,
    \qquad p_{\text{Haar}}=\frac{d+2}{d(d+1)}.
    \label{eq:reflection-return-values}
\end{equation}
For every relative-error $\varepsilon$-approximate unitary $2$-design $\mathcal{E}$,
\begin{equation}
    (1-\varepsilon)p_{\text{Haar}}
    \leq p_{\mathcal{E}}
    \leq (1+\varepsilon)p_{\text{Haar}}.
    \label{eq:relative-design-return}
\end{equation}
\end{proposition}

The first equality follows from $U^2=I$ for every $U\in\mathcal{R}$, while the second follows from the
standard Haar second-moment formula. The relative-error bounds are an immediate consequence of Lemma~\ref{lem:relative-two-uses}.

We now provide the delayed proof of of Proposition~\ref{prop:reflection-additive}.
\begin{proof}[Proof of Proposition~\ref{prop:reflection-additive}]
Write $S=F^{\otimes n}$ for the global swap, $P_\sigma=(I+\sigma S)/2$ for $\sigma=\pm1$, and $Q=(d^2-1)(d^2-9)$. Recall that $d=2^n\geq4$ and $R=VZV^\dagger$, where $V$ is Haar-random, $Z^2=I$, and $\Tr(Z)=0$.

For $\pi\in S_4$, let $W_\pi$ denote the permutation operator with matrix elements $(W_\pi)_{x_1x_2x_3x_4,y_1y_2y_3y_4}=\prod_{r=1}^4\delta_{x_r,y_{\pi(r)}}$. Specializing the moment formula of Ref.~\cite[Theorem~4.1]{matsumoto2013weingarten} to $a=b=d/2$ and $k=4$ gives
\begin{equation}
\EE_{R\sim\mathcal R}R^{\otimes4}
=\sum_{\pi\in S_4}c_\pi W_\pi,
\label{eq:reflection-fourth-moment}
\end{equation}
where the coefficients depend only on the cycle type and evaluate to
\begin{equation}
\begin{aligned}
c_{(1^4)}=c_{(3,1)}&=\frac{3}{Q},\\
c_{(2,1,1)}=c_{(4)}&=-\frac{d}{Q},\\
c_{(2,2)}&=\frac{d^2-6}{Q}.
\end{aligned}
\label{eq:reflection-fourth-moment-coefficients}
\end{equation}

Since $R^\dagger=R$, the second-moment channel is obtained by contracting this fourth tensor moment:
\begin{equation}
[\Phi_{\mathcal R}(X)]_{ij,k\ell}
=\sum_{a,b,c,e=1}^d
\left[\EE_{R\sim\mathcal R}R^{\otimes4}\right]_{ijce,abk\ell}
X_{ab,ce}.
\label{eq:reflection-moment-contraction}
\end{equation}
Substituting Eq.~\eqref{eq:reflection-fourth-moment-coefficients} into this contraction, subtracting the Haar channel
\begin{equation}
\Phi_{\mathrm{Haar}}(X)
=\sum_{\sigma=\pm1}\frac{2\Tr(P_\sigma X)}{d(d+\sigma)}P_\sigma,
\label{eq:reflection-haar-channel}
\end{equation}
and grouping the terms using $P_\sigma=(I+\sigma S)/2$ yields
\begin{equation}
\Phi_{\mathcal R}-\Phi_{\mathrm{Haar}}
=\mathcal P-\mathcal N,
\label{eq:reflection-cp-decomposition}
\end{equation}
where
\begin{align}
\mathcal P(X)
&=\frac{(3I-dS)X(3I-dS)}{3Q}
+\frac{2SXS}{3(d^2-1)}
\notag\\
&\quad+\frac{6}{Q}\sum_{\sigma=\pm1}
\left(1-\frac{3\sigma}{d}\right)\Tr(P_\sigma X)P_\sigma,
\label{eq:reflection-positive-map}\\
\mathcal N(X)
&=\frac{8}{Q}\sum_{\sigma=\pm1}(d-3\sigma)
P_\sigma\left[I_d\otimes\Tr_1(P_\sigma XP_\sigma)\right]P_\sigma.
\label{eq:reflection-negative-map}
\end{align}
Here $\Tr_1$ traces out the first of the two $d$-dimensional registers.

Both maps are completely positive. The first two terms of $\mathcal P$ have the form $X\mapsto AXA^\dagger$ with positive prefactors, and its remaining terms are positive multiples of the completely positive maps $X\mapsto\Tr(P_\sigma X)P_\sigma$. Each summand of $\mathcal N$ is a composition of completely positive maps, and all its coefficients are positive for $d\geq4$.

Because $\Phi_{\mathcal R}$ and $\Phi_{\mathrm{Haar}}$ are trace-preserving, Eq.~\eqref{eq:reflection-cp-decomposition} implies $\mathcal P^*(I)=\mathcal N^*(I)$, where the star denotes the Hilbert--Schmidt adjoint. For any completely positive map $\Lambda$, one has $\|\Lambda\|_\diamond=\|\Lambda^*(I)\|_\infty$. Consequently,
\begin{equation}
\begin{aligned}
\|\Phi_{\mathcal R}-\Phi_{\mathrm{Haar}}\|_\diamond
\leq\|\mathcal P\|_\diamond+\|\mathcal N\|_\diamond=2\|\mathcal N^*(I)\|_\infty.
\end{aligned}
\label{eq:reflection-diamond-reduction}
\end{equation}

Using $\Tr_1(P_\sigma)=(d+\sigma)I_d/2$ in Eq.~\eqref{eq:reflection-negative-map} gives
\begin{equation}
\mathcal N^*(I)
=\frac{4}{Q}\sum_{\sigma=\pm1}(d-3\sigma)(d+\sigma)P_\sigma.
\label{eq:reflection-adjoint-identity}
\end{equation}
The largest eigenvalue corresponds to $\sigma=-1$, so
\begin{equation}
\begin{aligned}
\|\Phi_{\mathcal R}-\Phi_{\mathrm{Haar}}\|_\diamond
&\leq\frac{8(d+3)(d-1)}{Q}\\
&=\frac{8}{(d+1)(d-3)}
\leq\frac{128}{5d^2}
<\frac{26}{d^2},
\end{aligned}
\label{eq:reflection-additive-error-bound}
\end{equation}
where the penultimate inequality follows from $(d+1)(d-3)\geq5d^2/16$ for $d\geq4$.
\end{proof}

\end{document}